%% file: main.tex
\pdfoutput=1
\PassOptionsToPackage{nopatch=footnote}{microtype}
\documentclass[acmsmall,screen,nonacm]{acmart}

\input{tex/preamble}

\begin{document}

\title{A Shared-Memory Programming Model for Distributed Quantum Computing}

\author{Le Chang}
\affiliation{%
  \institution{University of Maryland}
  \city{College Park}
  \state{MD}
  \country{USA}}
\email{lchang21@umd.edu}

\author{Runzhou Tao}
\affiliation{%
  \institution{University of Maryland}
  \city{College Park}
  \state{MD}
  \country{USA}}
\email{rztao@umd.edu}

\begin{abstract}
\input{tex/abstract}
\end{abstract}

\maketitle

\input{tex/intro}

\input{tex/relatedwork}
\input{tex/background}
\input{tex/overview}
\input{tex/compilation}
\input{tex/algorithm}
\input{tex/implementation}
\input{tex/example}
\input{tex/discussion}
\input{tex/conclusion}

\section*{AI Use}
The ideas, design, and claims of this work are the authors' own.
We used Claude Code to assist with implementing the extended OpenMP features, the \qsm runtime controller, and the executor used for evaluation.
We used ChatGPT and Claude Code to improve the grammar and sentence structure of the manuscript and to update the result summaries and plotting code.
The authors reviewed and validated the AI-assisted code and take responsibility for the implementation and manuscript.

\section*{Data-Availability Statement}
\qsm is open source at \url{https://github.com/VerifiedQC/QSM}.
The repository contains the \qsm compiler and runtime, the code that runs \qsm and the baseline plans on SeQUeNCe, the port of the QuComm planner, the end-to-end driver of IRIS and the stack of Andreesen et al., the benchmark programs, and the scripts that regenerate every results table and figure of this paper.
All results are produced in simulation on SeQUeNCe, and the repository runs on a single workstation.

\bibliographystyle{ACM-Reference-Format}
\bibliography{tex/ref}

\clearpage
\appendix
\input{tex/appendix}

\end{document}

%% file: tex/preamble.tex
\usepackage{booktabs}
\usepackage{subcaption}
\usepackage[cal=boondoxo]{mathalfa}
\DeclareMathAlphabet{\mathpzc}{OT1}{pzc}{m}{it}
\usepackage{color}
\usepackage{xspace}
\usepackage{pifont}
\usepackage{multicol,tabularx,capt-of}
\usepackage{multirow}
\usepackage{needspace}

\usepackage{graphicx}
\usepackage{enumitem}
\usepackage{algorithm}
\usepackage{algpseudocode}
\usepackage{longtable}
\usepackage{tikz}
\usepackage{setspace}
\usepackage{caption}
\usepackage{braket}
\usepackage{wrapfig}
\usepackage{hyperref}
\usepackage{amsmath,mathtools}
\usepackage{stmaryrd}
\usepackage{dblfloatfix}
\usepackage{makecell}
\usepackage{soul}
\usepackage{float}

\usepackage{listings}

\usepackage{qcircuit}

\usepackage[most]{tcolorbox}
\newtcolorbox{qsmboxed}{
  enhanced,
  breakable,
  colback=white,
  colframe=black,
  boxrule=0.4pt,
  left=6pt,right=6pt,top=6pt,bottom=6pt
}

\newcommand{\QsmBase}{QSM}
\newcommand{\NameStyle}[1]{\textsc{#1}}
\DeclareRobustCommand{\qsm}{\NameStyle{\QsmBase}\xspace}

\usepackage{xcolor}

\definecolor{QsmDefaultText}{HTML}{1F2937}
\definecolor{QsmComment}{HTML}{6B7280}
\definecolor{QsmNumber}{HTML}{94A3B8}
\definecolor{QsmShare}{HTML}{16537e}
\definecolor{QsmType}{HTML}{2986cc}
\definecolor{QsmCommand}{HTML}{6a329f}
\definecolor{QsmLineBg}{HTML}{F3F4F6}
\newcommand{\QsmBlockFont}{\ttfamily\fontsize{7}{8}\selectfont\color{QsmDefaultText}}

\lstdefinelanguage{QSM}{
  sensitive=false,
  alsoletter={.,:},
  morekeywords=[1]{shared,private},
  morekeywords=[2]{qarray,qblock},
  morekeywords=[3]{barrier,parallel,for,int,qif,begin\_phase,end\_phase,let,min,commu\_capacity,partition\_by\_home,spawn,join,in, const},
  basicstyle=\ttfamily\small\color{QsmDefaultText},
  commentstyle=\color{QsmComment}\itshape,
  numberstyle=\color{QsmNumber},
  keywordstyle=[1]{\color{QsmShare}\bfseries},
  keywordstyle=[2]{\color{QsmType}\bfseries},
  keywordstyle=[3]{\color{QsmCommand}},
  comment=[l]{//},
  morestring=[b]",
  morestring=[b]',
  breakatwhitespace=false,
  breaklines=true,
  keepspaces=true,
  showspaces=false,
  showstringspaces=false,
  showtabs=false,
  tabsize=2
}

\lstdefinestyle{qsm-block}{
    language=QSM,
    basicstyle=\QsmBlockFont,
    backgroundcolor=\color{QsmLineBg},
    xleftmargin=0.6em,
    framexleftmargin=0.6em,
    aboveskip=6pt,
    belowskip=6pt,
    showstringspaces=false,
    breaklines=true
}

\lstdefinelanguage{QSMC}[]{C}{
    sensitive=true,
    alsoletter={_.},
    keywordstyle=\color{QsmCommand},
    morekeywords=[2]{qubit,qblock},
    keywordstyle=[2]{\color{QsmType}\bfseries},
    morekeywords=[3]{qsm_qubit,qsm_qarray,qsm_block,quantum_device,h,xgate,rx,rz,cnot,cp,ufa,set_one,measure,qsm_bit,powmod,begin_phase,end_phase,request,FWD,BWD},
    keywordstyle=[3]{\color{QsmType}},
    morecomment=[l][\color{QsmShare}\bfseries]{\#pragma},
    commentstyle=\color{QsmComment}\itshape,
    stringstyle=\color{brown!70!black},
    showstringspaces=false
}

\lstdefinestyle{qsm-inline}{
    language=QSMC,
    basicstyle=\ttfamily\small\color{QsmDefaultText},
    breaklines=false,
    backgroundcolor=false,
    aboveskip=0pt,
    belowskip=0pt,
    xleftmargin=0pt
}

\lstdefinestyle{qsm-omp-inline}{
    style=qsm-inline,
    keywordstyle=\color{QsmShare}\bfseries,
    morekeywords=[4]{omp,target,device,parallel,single,for,barrier,nowait},
    keywordstyle=[4]{\color{QsmShare}\bfseries}
}

\newcommand{\code}[1]{{%
  \setlength{\fboxsep}{1.5pt}
  \colorbox{QsmLineBg}{\lstinline[style=qsm-inline]!#1!}%
}}

\newcommand{\ompcode}[1]{{%
  \setlength{\fboxsep}{1.5pt}
  \colorbox{QsmLineBg}{\lstinline[style=qsm-omp-inline]!#1!}%
}}

%% file: tex/abstract.tex
Distributed quantum computing (DQC) is essential for scaling quantum programs beyond the capacity of a single QPU, and communication between QPUs dominates its cost.
Most existing DQC compilers fix placement and communication plans before execution, even though entanglement generation is probabilistic and available resources change as programs arrive and finish.
DQC lacks a programming model in which programs name quantum objects and the system decides where each object lives and how each remote access is served.

In this work, we present Quantum Shared Memory (\qsm), a shared-memory programming model that gives a program one logical quantum memory across all QPUs.
This programming model leaves every communication decision to the runtime, which decides object placement, communication protocols, and auxiliary reuse online from current resources.
To keep these decisions correct, \qsm classifies every access to a quantum object as read-like or write-like, just like a shared memory distinguishes reads from writes.
Read-like accesses preserve an object's computational-basis values and can reuse entangled auxiliaries across compatible operations.
Write-like accesses require exclusive use and must follow program order relative to conflicting accesses.
We prove that every completed execution the runtime selects yields the same result as the sequential program.

We evaluate \qsm against three static DQC compilers on six quantum benchmarks.
Under a real trapped-ion setting \qsm reduces completion time by 56.8\% on average compared with QuComm, with speedups of up to $9.39\times$.
\qsm also reduces completion time by 56.1\% on average compared with IRIS and by 66.6\% compared with the DQC stack of Andreesen et al.
\qsm uses fewer entangled pairs than all three systems on nearly every benchmark.
When three programs share two QPUs, placement decided at run time frees two of them from remote communication.

%% file: tex/intro.tex
\section{Introduction}
\label{sec:intro}

Quantum computing enables polynomial-time integer factoring through Shor's algorithm~\cite{Shor1997}.
By current estimates, large-scale fault-tolerant quantum applications need hundreds of thousands to millions of physical qubits, far more than any single quantum processing unit (QPU) holds~\cite{Beverland2022Advantage,GidneyEkera2021}.
Distributed quantum computing (DQC) addresses this gap by executing one quantum program across multiple smaller QPUs connected by a quantum network \cite{Ferrari2023Modular}.
In that setting, qubits interact through non-local mechanisms such as teleportation and remote gate execution.

A key challenge in DQC is deciding where quantum states should reside and how operations across QPUs should be carried out.
Remote operations use Einstein-Podolsky-Rosen (EPR) pairs, which are pairs of entangled qubits shared between QPUs.
Generating such pairs is costly because each attempt has a low chance of success.
For example, \citet{Main2025Distributed} report that generating one entangled pair between two trapped-ion modules takes 7,084 attempts and 103\,ms on average.
This cost makes placement and communication decisions crucial to the performance of distributed quantum programs. 

Most existing DQC compilers make these decisions before execution begins \cite{Wu2022AutoComm,Wu2023QuComm,Andreesen2026DQC,Yun2026IRIS}.
They analyze one fixed circuit, partition it across QPUs, and fix its placement and communication pattern before execution.
Their communication plans are tied to the chosen mapping and must be rebuilt when that mapping changes.

These static methods reduce the EPR pairs of a single program. They cannot adapt to a network whose state changes at run time. 
For example, programs that run on the same QPUs compete for communication resources and delay one another. 
Also, as programs arrive and finish on shared QPUs, the data qubits available for placing new programs change.
Placement and communication should therefore be decided together at run time and remain adjustable as execution proceeds.

In this paper, we present Quantum Shared Memory (\qsm), a shared-memory programming model for DQC that defers physical placement and communication decisions to the runtime.
\qsm provides one logical quantum memory across multiple QPUs, allowing programs to express local and remote quantum operations through the same interface.
A program states which objects each operation accesses and which operations can run in parallel, and the runtime uses this structure to place objects and to serve each remote access from the resources available when it is ready.

\qsm is inspired by classical Distributed Shared Memory (DSM).
A DSM gives programs one address space over the memories of many machines, serves reads from local copies, and invalidates the copies before a write~\cite{Li1988IVY,LiHudak1989TOCS}.
However, a DSM setting cannot be carried over to quantum memory directly.
Unlike classical data, an arbitrary unknown quantum state cannot be copied, as established by the No-Cloning Theorem.
Therefore, \qsm maintains a home location for each object.
Prior work~\cite{Eisert2000,Yimsiriwattana2005} shows that a qubit's computational-basis value can be shared with another QPU through a cat-entangled auxiliary, which then stands in for the qubit in controlled gates.
An entangled auxiliary can represent those basis values at another QPU without creating an independent copy of the object's quantum state.
Based on this observation, \qsm classifies every access as read-like or write-like.
Read-like accesses are served through these entangled auxiliaries, which are retired before a write-like access, as a DSM invalidates cached copies before a write.
These access modes let the runtime change placement, protocols, and auxiliary reuse without changing what the program computes.
Static compilers find such reuse by searching the circuit in repeated passes.
The access modes expose reuse opportunities directly to the runtime, which retains an auxiliary for compatible accesses without searching over alternative communication plans.

Our implementation of \qsm consists of a programming frontend and a runtime backend.
The frontend provides an OpenMP interface~\cite{OpenMP50} for expressing quantum operations on logical objects, along with operation order, parallelism, and synchronization.
Its compiler preserves this structure, and its runtime library records quantum operations as the host program executes.
The backend uses these records to place quantum objects and generate per-QPU operation lists.
Its centralized runtime controller coordinates shared accesses.
Compatible read-like accesses to the same object at one remote QPU can reuse a single entangled auxiliary qubit, reducing EPR consumption.

We connect the runtime backend to the SeQUeNCe quantum-network simulator~\cite{Wu2021SeQUeNCe} and we evaluate \qsm on six benchmarks covering the Quantum Fourier Transform (QFT), the Quantum Approximate Optimization Algorithm (QAOA), Bernstein-Vazirani (BV), ripple-carry addition (RCA), the order-finding core of Shor's algorithm, and multi-controlled gate circuits (MCTR).
We select QuComm~\cite{Wu2023QuComm} as the main baseline.
QuComm is a static DQC compiler that reduces communication through remote-gate grouping and collective communication.
QuComm extends AutoComm~\cite{Wu2022AutoComm} and comes from the same group.
Our main results use the parameters of a real trapped-ion DQC system~\cite{Main2025Distributed}.

\qsm's advantage grows as each EPR pair takes longer to generate.
Under the trapped-ion setting one pair takes 103\,ms.
There \qsm reduces completion time by 56.8\% on average, with speedups of up to $9.39\times$.
\qsm also reduces completion time by 56.1\% on average compared with IRIS~\cite{Yun2026IRIS} and by 66.6\% compared with the DQC stack of \citet{Andreesen2026DQC}.
The lead holds even with their mapping and compilation time left out (Appendix~\ref{app:iris}).
When three programs share two QPUs, placement decided at run time frees two of them from remote communication.

\needspace{6\baselineskip}
\subsection{Contributions}

We make the following contributions.
\begin{itemize}
    \item \textbf{A shared-memory programming model for DQC.}
    We present \qsm, which gives a DQC program one logical quantum memory across QPUs.
    Programs name logical objects, which leaves placement and communication decisions to the runtime.
    \qsm classifies every access as read-like or write-like from the gate's unitary alone, and we prove that every completed execution the runtime selects yields the same result as the sequential program.
    \item \textbf{An implementation of \qsm.}
    We implement \qsm with a frontend that extends OpenMP and preserves program structure, and a runtime that decides object placement, communication protocols, and auxiliary reuse online from current resources.
    \item \textbf{Evaluation against static DQC compilers.}
    We evaluate \qsm against QuComm, IRIS, and the stack of Andreesen et al. on six benchmarks.
    We also evaluate it on multi-program workloads.
    \qsm uses fewer EPR pairs than all three on nearly every benchmark and reduces completion time by 56.8\% on average compared with QuComm under a real trapped-ion setting.
\end{itemize}

%% file: tex/relatedwork.tex
\section{Related Work}
\label{sec:related}

\paragraph{Distributed Quantum Compilation}
DQC compilers map quantum circuits onto networked QPUs through circuit partitioning, qubit placement, and remote-operation scheduling~\cite{Ferrari2023Modular,Ovide2023MultiCoreMapping,Escofet2025Revisiting,AndresMartinez2019PRA,Cuomo2023ToQC}.
QuComm~\cite{Wu2023QuComm} groups remote gates across several QPUs into collective communication blocks.
These systems encode their optimization decisions in explicit placement and communication plans.
Stochastic entanglement generation and changing resource availability make execution conditions differ from planning-time assumptions.
\qsm decides object locations, execution sites, communication protocols, and auxiliary reuse when remote operations become ready, using current resources.
Among recent DQC compilers, IRIS~\cite{Yun2026IRIS} combines utility-driven lookahead, multi-candidate block scheduling, and EPR-capacity-aware early scheduling to reduce teleportations and execution latency.
The DQC stack of \citet{Andreesen2026DQC} provides modular interfaces for topology-aware circuit partitioning, reconstruction, and scheduling, supporting hardware-software co-design.
Our evaluation runs every plan through one executor and device model, so it compares decisions and not implementations.
We ported QuComm's planner into this executor and checked it against the Python original.
The stack of Andreesen et al. partitions circuits itself, and IRIS schedules the mapping from the mapper it ships with.
Appendix~\ref{app:iris} compares EPR use and completion time with both under the trapped-ion setting, with their mapping and compilation time left out.

\paragraph{Runtime Scheduling and Multi-Tenant DQC}
\citet{Promponas2025RL} use reinforcement learning to adapt EPR generation, qubit routing, and remote-operation scheduling to the current system state, minimizing expected circuit execution time under stochastic entanglement generation.
CloudQC~\cite{Zhou2025CloudQC} places the circuits of several tenants on shared QPUs and schedules network resources for them to reduce job completion time.
UNIQ~\cite{Zhong2026UNIQ} couples qubit placement, EPR inventory, and gate scheduling to reduce execution time and communication cost.
Its just-in-time (JIT) mechanism times EPR generation within a fixed-placement plan, and its multi-tenant evaluation combines independent circuits into one dependency graph.
After placement, CloudQC and UNIQ allocate and schedule EPR resources for remote gates.
\qsm uses access modes to let compatible gates share entangled auxiliaries, reducing EPR consumption under a limited communication-qubit budget.
The decisions of CloudQC and UNIQ are policies tuned to a workload class.
In \qsm, access modes decide which realizations preserve program semantics, and the runtime chooses among them from current resources.
Such policies can run inside the \qsm runtime.

\paragraph{Distributed Quantum Programming.}
NetQASM~\cite{Dahlberg2022NetQASM} provides a low-level instruction set for hybrid quantum-classical programs, including local quantum gates and remote entanglement generation.
InQASM~\cite{VazquezPerez2025InQASM} compiles InQuIR programs into NetQASM.
\qsm sits above this level.
A program accesses shared logical objects, and the runtime decides the placement and the remote-access protocol that such an instruction set would spell out.
QMPI~\cite{Haner2021QMPI} extends MPI with quantum point-to-point and collective operations, where the program names the destination node and chooses copy semantics through entanglement or move semantics through teleportation.
A \qsm program names neither a destination QPU nor a communication protocol.
\qsm's access modes determine which operations an entangled auxiliary can serve and when the auxiliary is retired.
OpenMP-Q~\cite{Mittal2026OpenMPQ} extends OpenMP's target model to offload quantum circuits and execute independent circuit instances on multiple QPUs.
\qsm uses OpenMP to express parallel operations within one distributed quantum program, coordinating shared-object accesses and communication across QPUs.

\paragraph{Distributed Shared Memory.}
Classical DSM systems such as IVY~\cite{LiHudak1989TOCS} and TreadMarks~\cite{Keleher1994TreadMarks} provide a shared-memory view over physically distributed memories and manage data movement and coherence at run time.
Partitioned global address space languages such as UPC~\cite{Carlson2000IntroductionTU}, X10~\cite{Charles2005X10}, and Chapel~\cite{Chamberlain2007Chapel} combine access to distributed data with mechanisms for expressing locality and parallel execution.
\qsm adopts the shared-memory principle of letting programs name logical objects while the system manages their physical location and remote access.
The No-Cloning Theorem prevents \qsm from replicating quantum states as classical DSM replicates data.
\qsm serves remote accesses through state teleportation or entangled auxiliary qubits, with read-like and write-like access modes deciding what can be shared and what needs exclusive use.
Jade~\cite{Rinard1993Jade} uses declared accesses to shared objects to identify concurrency and coordinate tasks.
\qsm derives access modes from quantum-gate semantics, enabling compatible operations to reuse entangled auxiliaries while preserving sequential program semantics.

%% file: tex/background.tex
\section{Quantum Background}
\label{sec:background}

This section reviews qubits, entanglement, and remote operations needed for the design of \qsm.
For a broader introduction to quantum computing, we refer readers to \citet{NielsenChuang2010}.

\subsection{Qubits, Entanglement, and No-Cloning}

The basic unit of quantum information is the qubit.
Unlike a classical bit, which is either 0 or 1, a qubit can be in basis state $|0\rangle$, basis state $|1\rangle$, or a superposition $\alpha |0\rangle + \beta |1\rangle$ with $|\alpha|^2 + |\beta|^2 = 1$.
A quantum program applies gates and measurements to named qubits in a specified order.
Multiple qubits can also be entangled, meaning that they cannot be described independently.
A standard two-qubit example is the EPR pair~\cite{Einstein1935}
$
|\Phi^+\rangle = \frac{1}{\sqrt{2}} (|00\rangle + |11\rangle),
$
which is a basic resource for distributed quantum protocols.
A generalized multi-qubit example is the Greenberger-Horne-Zeilinger (GHZ) state~\cite{GHZ1989}
$
|GHZ\rangle_n = \frac{1}{\sqrt{2}} (|0\rangle^{\otimes n} + |1\rangle^{\otimes n}).
$
EPR pairs and GHZ states provide the entanglement resources for the remote-operation protocols described next.

The \textbf{No-Cloning Theorem}~\cite{WoottersZurek1982} states that an arbitrary unknown quantum state cannot be copied.
This is the key constraint that distinguishes our setting from classical shared memory.
As a result, a quantum shared memory cannot serve shared accesses from local copies of a state.
A shared logical object must instead denote one live quantum state whose access is managed by the system.

\subsection{Remote Operations in DQC}

\begin{figure}[t!]
  \vspace{-\intextsep}
  \centering
  \includegraphics[width=\linewidth]{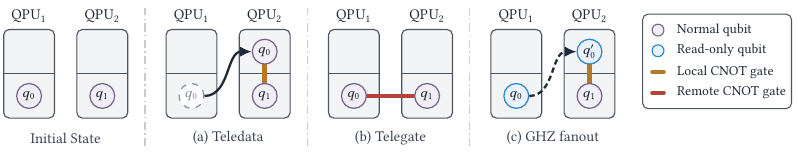}
  \caption{Three common protocols of a remote controlled operation.
  \textbf{Teledata} moves a qubit state to a remote site.
  \textbf{Telegate} realizes the operation remotely without migrating the data.
  \textbf{GHZ-fanout} distributes one control to multiple remote targets.}
  \label{fig:commu}
\end{figure}

Distributed quantum computing connects multiple QPUs through quantum and classical links.
A remote controlled operation can be implemented by different protocols.
Figure~\ref{fig:commu} shows the three protocols most relevant to this paper.

\begin{itemize}
  \item \textbf{Teledata} uses teleportation~\cite{Bennett1993} to move a qubit state to another QPU, after which subsequent operations execute locally.
  It pays off when many later operations use that qubit at the destination.
  \item \textbf{Telegate}~\cite{Eisert2000} leaves the qubits in place and applies the gate through an entangled auxiliary qubit at the remote QPU.
  The auxiliary can serve several controlled operations with the same control before it is measured away.
  \item \textbf{GHZ-fanout}~\cite{Yimsiriwattana2005} uses a GHZ state to give one control an auxiliary on each of several remote QPUs.
  Compatible operations with that control can then execute in parallel on those QPUs.
\end{itemize}

These protocols all consume entanglement resources, such as EPR pairs or GHZ states.
They differ in where the state ends up, which later operations become local, and how many QPUs act at once.
Which protocol is best depends on where the operands are, which operations follow, and which links hold entanglement when the operation is ready.
\qsm reads the upcoming operations before they run and chooses the protocol from the operand locations and the entanglement available when the operation is ready.

%% file: tex/overview.tex
\section{Overview}
\label{sec:overview}

We use GHZ state preparation to illustrate the path from a \qsm C program to execution across multiple QPUs.
The example shows how compatible accesses to one control qubit let three remote controlled-NOT (CNOT) gates share a single EPR pair.

\subsection{System Organization}
\label{sec:overview:system}

\begin{figure}[t]
\centering
\includegraphics[width=\linewidth]{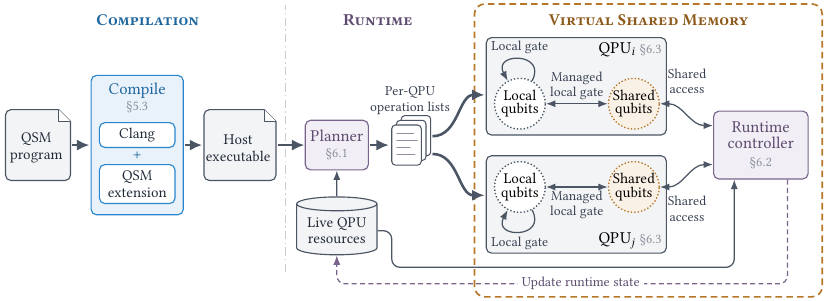}
\caption{\qsm workflow. Local and shared mark the per-phase classification of qubits.}
\label{fig:qsm-overview}
\end{figure}

Figure~\ref{fig:qsm-overview} shows \qsm's programming frontend and runtime backend.
Barriers divide the execution of a program into phases.
As the program runs, the frontend records the quantum operations of each phase.
The backend has three parts.
A planner places logical objects and turns the recorded operations of each phase into per-QPU operation lists.
A runtime controller coordinates shared accesses, chooses execution sites and communication protocols, moves objects between QPUs, and manages communication resources.
An execution agent at each QPU runs its list and carries out the protocol steps the controller chooses.
Our implementation runs the QPU agents against simulated devices and quantum links provided by SeQUeNCe~\cite{Wu2021SeQUeNCe}.

The \emph{QPU fabric} is a collection of QPUs, quantum links, and classical control channels available to the runtime.
Each QPU has data qubits that hold program states and communication qubits that support entanglement generation and remote operations.
Quantum links provide remote entangled pairs between connected QPUs, while classical channels carry control signals.
The runtime tracks the live state of the QPU fabric, including free data and communication qubits and available entanglement.
The program accesses quantum objects across QPUs through a single logical shared-memory view.
The runtime maintains this view by recording each object's home QPU and coordinating access to its state.

\subsection{GHZ State Preparation as a Running Example}
\label{sec:overview:ghz}

Starting from $n$ qubits initialized to $\ket{0}$, GHZ preparation produces $(\ket{0}^{\otimes n}+\ket{1}^{\otimes n})/\sqrt{2}$.
Figure~\ref{fig:ghz-program} shows a six-qubit circuit, its \qsm C program, and the planner's per-QPU operation lists for an illustrative placement on two QPUs.

\begin{figure}[tbp]
\centering
\lstset{
  language=QSMC,
  basicstyle=\ttfamily\fontsize{6}{6.2}\selectfont\color{QsmDefaultText},
  columns=fullflexible,
  aboveskip=0pt,
  belowskip=0pt
}
\begin{subfigure}[t]{0.49\linewidth}
\vspace{0pt}
\centering
\makebox[\linewidth][c]{\resizebox{0.65\linewidth}{!}{%
$\Qcircuit @C=1em @R=0.7em {
  \lstick{x[0]} & \gate{H} & \ctrl{1} & \ctrl{2} & \ctrl{3} & \ctrl{4} & \ctrl{5} & \qw \\
  \lstick{x[1]} & \qw & \targ & \qw & \qw & \qw & \qw & \qw \\
  \lstick{x[2]} & \qw & \qw & \targ & \qw & \qw & \qw & \qw \\
  \lstick{x[3]} & \qw & \qw & \qw & \targ & \qw & \qw & \qw \\
  \lstick{x[4]} & \qw & \qw & \qw & \qw & \targ & \qw & \qw \\
  \lstick{x[5]} & \qw & \qw & \qw & \qw & \qw & \targ & \qw
}$}}
\caption{Six-qubit GHZ circuit.}
\label{fig:ghz-logical-circuit}
\end{subfigure}
\hfill
\begin{subfigure}[t]{0.49\linewidth}
\vspace{0pt}
\begin{lstlisting}
void ghz(int n) {
  qubit **x = qsm_qarray("x", n);
  #pragma omp target device(quantum_device())
  #pragma omp parallel
  {
    #pragma omp single
    h(x[0]);
    #pragma omp for
    for (int i = 1; i < n; ++i) cnot(x[0], x[i]);
  } }
\end{lstlisting}
\caption{\qsm source with $n=6$.}
\label{fig:ghz-c-program}
\end{subfigure}

\par\vspace{2pt}
\begin{subfigure}[t]{0.49\linewidth}
\vspace{0pt}
\begin{lstlisting}
phase 1  local  p1.single:0  h(x0)
phase 2  managed objects  x0 x3 x4 x5
  managed local  @0:0 cnot(x0,x1)  reads x0: execute, notify
  managed local  @1:0 cnot(x0,x2)  reads x0: execute, notify
  remote         @2:0 cnot(x0,x3)  request
  remote         @3:0 cnot(x0,x4)  request
  remote         @4:0 cnot(x0,x5)  request
access list x0:  @0 R  @1 R  @2 R  @3 R  @4 R
\end{lstlisting}
\caption{QPU 0 operation list for $x[0],x[1],x[2]$.}
\label{fig:ghz-qpu-0}
\end{subfigure}
\hfill
\begin{subfigure}[t]{0.49\linewidth}
\vspace{0pt}
\begin{lstlisting}
phase 1  (no operations)
phase 2  managed objects  x0 x3 x4 x5
  remote  @2:0 cnot(x0,x3)  request
  remote  @3:0 cnot(x0,x4)  request
  remote  @4:0 cnot(x0,x5)  request
\end{lstlisting}
\caption{QPU 1 operation list for $x[3],x[4],x[5]$.}
\label{fig:ghz-qpu-1}
\end{subfigure}
\caption{GHZ program, circuit, and the planner's per-QPU operation lists for an illustrative placement.
Operation names abbreviate the record's \texttt{p2.loop1@i:0}, and R marks a read-like access.}
\label{fig:ghz-program}
\end{figure}

The GHZ program allocates six logical qubits using \code{qsm_qarray} and expresses its operations in a quantum region, which \qsm provides by extending the OpenMP \ompcode{target} region for quantum execution.
The \ompcode{omp single} region selects one thread to apply the Hadamard gate to $x[0]$ once.
The \ompcode{omp for} loop distributes the five CNOT operations across threads, expressing parallel work on the five target qubits.

An implicit barrier is introduced by \ompcode{single}.
This barrier separates the Hadamard into phase~1 and the five CNOTs into phase~2, ensuring that the superposition is created before it is distributed.
Following OpenMP, each \ompcode{single} region and each loop iteration is a \emph{unit of work}.
The five units of work in phase~2 share a read-like control access to $x[0]$ and have write-like accesses to distinct targets $x[1]$ through $x[5]$, which lets them reuse entanglement.

Assume two QPUs, each with three data qubits and additional communication qubits, connected by a quantum link.
For the placement illustrated in Figure~\ref{fig:ghz-program}, $x[0]$, $x[1]$, and $x[2]$ reside on QPU~0, while $x[3]$, $x[4]$, and $x[5]$ reside on QPU~1. 
The planner generates the two QPU operation lists shown below the program.
QPU~0 executes the Hadamard in phase~1, while QPU~1 has no operations in that phase.
In phase~2, the CNOTs targeting $x[1]$ and $x[2]$ stay on QPU~0, and the other three CNOTs appear in both lists because they involve both QPUs.

\begin{figure}[t]
\centering
\includegraphics[width=\linewidth]{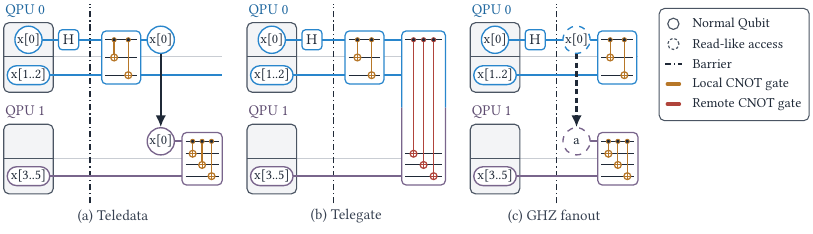}
\caption{GHZ realizations on two QPUs. Teledata migrates the control, telegate serves gates individually,
and a kept auxiliary $a$ serves the three remote CNOTs.}
\label{fig:ghz-realizations}
\end{figure}

Because the three remote CNOTs access $x[0]$ from QPU~1, the planner marks $x[0]$ as managed for phase~2 and the controller coordinates every access to it.
The two local CNOTs only read $x[0]$, so QPU~0's agent executes them directly and notifies the controller.
For the three remote CNOTs, the controller receives requests from both agents and checks whether the fabric has a free qubit for teledata, free communication qubits, and available EPR pairs.
Figure~\ref{fig:ghz-realizations} illustrates three ways to realize these accesses.
Teledata can move $x[0]$ to an available receiving qubit at QPU~1, where the three CNOTs then execute locally.
Independent per-gate telegate rounds keep $x[0]$ at QPU~0 and serve each remote CNOT with its own EPR pair.

The three remote CNOTs share a read-like control and have distinct targets, so \qsm keeps one entangled auxiliary qubit $a$ at QPU~1 as their local control.
One EPR pair then serves all three gates, and per-gate telegate would consume three.
After the three CNOTs complete, the runtime retires $a$ by measuring it in the $X$ basis and applying a conditional $Z$ correction to $x[0]$, which leaves the six data qubits in the GHZ state.
The next two sections detail \qsm's programming model and compilation, followed by runtime execution.

%% file: tex/compilation.tex
\section{\qsm Programming Model and Compilation}
\label{sec:lang}

\qsm programs express quantum operations on logical objects through an OpenMP interface.
This section presents the syntax and access semantics that define the \qsm programming model, then follows a program through compilation and execution to the phase records the runtime consumes.

\subsection{\qsm Syntax}
\label{sec:lang:surface}

Figure~\ref{fig:qsm-syntax} summarizes the quantum-object declarations, operations, and quantum region used by \qsm programs.
\qsm programs use C expressions and control flow, with quantum operations written as function calls.
Inside a quantum region \qsm supports C assignments, conditionals, and loops around quantum operations.
\qsm uses standard OpenMP constructs to express parallel work and synchronization within quantum regions.

\begin{figure}[t]
  \centering
  \footnotesize
  \[
  \begin{array}{l@{\quad}l@{\;}c@{\;}l}
    \multicolumn{4}{l}{e \in \text{C expressions} \qquad \mathit{CStmt} \in \text{C assignments, conditionals, and loops}} \\[0.3em]
    \text{(Quantum Declaration)} & \mathit{Decl} & ::= & \texttt{qubit *q = qsm\_qubit("name");} \mid \texttt{qubit **a = qsm\_qarray("name", e);} \\
      & & \mid & \texttt{qblock *b = qsm\_block("name", e);} \\[0.3em]
    \text{(Quantum Object)} & o & ::= & q \mid a[e] \mid b \\[0.3em]
    \text{(Quantum Gate)} & \mathit{Gate} & ::= & g\texttt{(}\bar{o}\,[,\bar{e}]\texttt{);} \\[0.3em]
    \text{(Statement)} & \mathit{Stmt} & ::= & \mathit{Gate} \mid \texttt{m = measure(o);} \mid \mathit{CStmt} \\[0.3em]
    \text{(Quantum Region)} & \mathit{Offload} & ::= & \texttt{\#pragma omp target device(quantum\_device())}\ \{\mathit{Stmt}^{*}\}
  \end{array}
  \]
  \caption{Selected syntax of the \qsm OpenMP interface, with ordinary C expressions and control flow inherited.}
  \label{fig:qsm-syntax}
\end{figure}

Here, \code{qsm_qubit} declares a single qubit, and \code{qsm_qarray} declares an array whose qubits can be accessed by index.
\code{qsm_block} declares a block of a specified number of qubits.
A block is one logical object placed and moved as a unit.
The qubits of an array are separate logical objects that can sit on different QPUs.
Programs name logical objects without assigning them to physical QPUs.

In Figure~\ref{fig:qsm-syntax}, $g$ denotes a quantum gate name, $\bar{o}$ is a comma-separated list of quantum operands, and the optional $\bar{e}$ is a comma-separated list of classical parameters.
Examples include \code{h(x[0])}, \code{cnot(x[0], x[i])}, and \code{cp(x[j], x[i], angle)}.
Measurement accepts a single-qubit operand, either $q$ or $a[e]$.
The measurement result becomes visible to the host after the barrier that ends the measurement's phase, and the measured object is released at that barrier.
Host code in the same phase cannot read the result, and the runtime reports such a read as an error.
Host code after the barrier reads it and decides the operations of the next phase, so lookahead planning stops at a phase that measures (\S\ref{sec:runtime:planning}).
Barriers thus serve as the points where the host observes measurement outcomes, matching OpenMP's flush semantics at barriers.

\subsection{\qsm Semantics}
\label{sec:lang:semantics}

\qsm assigns an access mode to each logical object used by an operation.
The mode determines which accesses can share an object and which require exclusive use.
For a gate call $g$ with evaluated operands and classical parameters, let $U_g$ be its unitary operator and $\ket{\psi}$ the joint state of the logical qubits.
For a gate $g$ and two groups of gate calls $S_1$ and $S_2$ we write
\[
  \llbracket g\rrbracket(\ket{\psi})=U_g\ket{\psi},
  \qquad
  \llbracket S_1\,S_2\rrbracket
  =\llbracket S_2\rrbracket\circ\llbracket S_1\rrbracket.
\]

\paragraph{Access modes.}
An access to object $o$ is \emph{read-like}, written $\mathsf{R}$, when $U_g$ is diagonal on $o$ in the computational basis.
Formally,
\[
  \operatorname{mode}(g,o)=\mathsf{R}
  \quad\Longleftrightarrow\quad
  U_g=\sum_z\ket{z}\!\bra{z}_o\otimes V_z,
\]
where $z$ ranges over the basis states of $o$ and each $V_z$ is a unitary on the remaining operands.
This form preserves the basis value of $o$ while allowing its phase and its entanglement with other objects to change.
All other unitary accesses are \emph{write-like}, written $\mathsf{W}$, and require exclusive use of the object.
Measurement also requires write-like access.
The backend records these modes for its supported gates and assigns write-like access to unrecognized gates.

Intuitively, a read-like operation uses an object's computational-basis value as a control or applies a phase while preserving that value.
The object can therefore keep serving as a control while phases and entanglement accumulate.

Let $R(g)$ and $W(g)$ be the sets of objects accessed in these two modes.
Table~\ref{tab:qsm-semantics} gives examples from the \qsm interface.
For CNOT, the control access is read-like and the target access is write-like.
The \code{ufa} gate of Shor's order finding multiplies the block $b$ by $a$ modulo $n$ when its control $c$ is set, so the control access is read-like and the block access is write-like.
The controlled-phase (CP) gate is diagonal on both operands, so both accesses are read-like.
The same criterion classifies both operands of controlled-Z (CZ) and controlled-$R_z$ (CRZ) gates as read-like.
The criterion also applies to groups of gates.
The CNOT-RZ-CNOT gates of a QAOA cost term can be written as single-qubit phase rotations and a CP gate.
Together they are diagonal on both qubits, so both accesses are read-like.
The planner performs this rewrite, as \S\ref{sec:runtime:planning} describes.
Consecutive CNOTs with a common target are CZ gates between two Hadamards on that target, so their accesses to the target are read-like as well.

\begin{table}[!htbp]
  \centering
  \footnotesize
  \caption{Read-like and write-like accesses of \qsm operations.}
  \label{tab:qsm-semantics}
  \renewcommand{\arraystretch}{1.2}
  \begin{tabular}{@{}lll@{}}
    \toprule
    Operation $g$ & $R(g)$ & $W(g)$ \\
    \midrule
    \texttt{h(q)}, \texttt{xgate(q)}, \texttt{rx(q, angle)} & $\varnothing$ & $\{q\}$ \\
    \texttt{rz(q, angle)} & $\{q\}$ & $\varnothing$ \\
    \texttt{cnot(c, t)} & $\{c\}$ & $\{t\}$ \\
    \texttt{cp(c, t, angle)} & $\{c,t\}$ & $\varnothing$ \\
    \texttt{ufa(c, b, a, n)} & $\{c\}$ & $\{b\}$ \\
    \texttt{measure(q)} & $\varnothing$ & $\{q\}$ \\
    \bottomrule
  \end{tabular}
\end{table}

\paragraph{Compatible accesses.}
Two operations $g$ and $h$ are compatible when every object they share is read-like for both, which gives the condition
\[
\begin{aligned}
  g\mathrel{\sim}h\quad\Longleftrightarrow\quad
  &W(g)\cap\bigl(R(h)\cup W(h)\bigr)=\varnothing\quad\text{and}
  &W(h)\cap\bigl(R(g)\cup W(g)\bigr)=\varnothing.
\end{aligned}
\]
This is the condition of \citet{Bernstein1966} with read-like and write-like accesses in place of reads and writes.
Qrisp~\cite{Seidel2023Qrisp} calls a gate that commutes with $Z$ on a qubit permeable on that qubit and uses the property to uncompute values, and \qsm uses the same property to decide which accesses an entangled auxiliary at another QPU can serve.
For unitary gates, this condition guarantees that their denotations commute, giving
\[
  g\mathrel{\sim}h
  \quad\Longrightarrow\quad
  \llbracket h\rrbracket\circ\llbracket g\rrbracket
  =\llbracket g\rrbracket\circ\llbracket h\rrbracket.
\]
Both gates preserve the computational-basis values of their shared objects.
For each fixed basis value of the shared objects the remaining operands are disjoint, so the two conditional unitaries commute.
Thus, CNOTs with a common control and distinct targets are compatible.
A write-like access between two read-like accesses ends the interval over which they can share an object.
For example, in $\mathrm{CP}(c_1,t)$, $H(t)$, $\mathrm{CP}(c_2,t)$, the two CP accesses to $t$ are read-like, and the write-like Hadamard keeps them on opposite sides.
The runtime retires every auxiliary qubit that serves $t$, which disentangles it from $t$, before granting the Hadamard exclusive access.
Within a phase, the sequential order is the order in which a single thread would execute the program, given by region, iteration coordinate, and position within each unit of work.
Two operations conflict when they are not compatible or when both write the same result slot, and conflicting operations execute in this sequential order.
The runtime reuses entangled auxiliary qubits across compatible remote read-like accesses, as \S\ref{sec:runtime} describes.

\paragraph{Correctness.}
The runtime chooses placements, execution sites, protocols, and auxiliary lifetimes, and none of these choices changes what a program computes.
\begin{theorem}
\label{thm:correctness}
Every completed \qsm execution that follows the access, realization, and retirement rules of \S\ref{sec:runtime} yields the same final logical state and the same distribution of measurement outcomes as a sequential execution of the program.
\end{theorem}
The physical state equals the logical state with the basis value of each object copied into its live auxiliaries.
A read-like gate served at an auxiliary therefore acts on each basis component as it would on the object, and retiring the auxiliary removes the copy while preserving the logical state.
Appendix~\ref{app:proofs} proves the theorem.

\subsection{From Program to Phase Records}
\label{sec:lang:recording}

Classical DSM moves memory in pages and makes it consistent at synchronization points, and it plans the communication this takes only when a compiler supplies the accesses in advance~\cite{Keleher1994TreadMarks,Lu1997IrregularDSM}.
For \qsm, communication is the cost that matters, so it needs the accesses of a phase before the phase runs to choose protocols and prepare entanglement ahead of time.
\qsm therefore takes the run-time parallelization approach of \citet{Saltz1991Inspector}, which inspects a loop before executing it.
The host executes the C program and writes a \emph{phase record} for each phase with the evaluated loop bounds, operand indices, and gate parameters.
The planner turns each phase record into the per-QPU operation lists of \S\ref{sec:runtime:planning}.

\begin{figure}[t]
\centering
\lstset{
  language=QSMC,
  basicstyle=\ttfamily\fontsize{6}{6.2}\selectfont\color{QsmDefaultText},
  columns=fullflexible,
  aboveskip=0pt,
  belowskip=0pt
}
\begin{subfigure}[t]{0.56\linewidth}
\vspace{0pt}
\footnotesize
\[
\begin{array}{@{}l@{\quad}l@{\;}c@{\;}l@{}}
  \multicolumn{4}{@{}l}{\mathit{object} \in \text{declared objects} \quad \mathit{role} \in \{\texttt{control}, \texttt{target}, \texttt{measure}\}} \\[0.3em]
  \text{(Operation)} & \mathit{Op} & ::= & \mathit{id}\ g\ (\mathit{role}\ \mathit{object})^{*}\ [\bar{e}] \\[0.3em]
  \text{(Region)} & \mathit{Region} & ::= & \texttt{single}\ \mathit{id}\ \mathit{Op}^{*} \\
  & & \mid & \texttt{loop}\ \mathit{id}\ [\mathit{lower},\mathit{upper})\ \mathit{step}\ (\mathit{index}\ \mathit{Op}^{*})^{*} \\[0.3em]
  \text{(Phase)} & \mathit{Phase} & ::= & \mathit{Region}^{*}\ \texttt{barrier} \\[0.3em]
  \text{(Record)} & \mathit{Rec} & ::= & (\mathit{object}\ \mathit{size})^{*}\ \mathit{Phase}^{*}
\end{array}
\]
\caption{Phase record syntax.}
\label{fig:record-grammar}
\end{subfigure}
\hfill
\begin{subfigure}[t]{0.42\linewidth}
\vspace{0pt}
\begin{lstlisting}
objects  x0 .. x5, 1 data qubit each
phase 1  region p1.single (single)
  p1.single:0   h     target x0
  barrier
phase 2  region p2.loop1 (loop)
         lower 0  upper 5  step 1
  p2.loop1@0:0  cnot  control x0  target x1
  p2.loop1@1:0  cnot  control x0  target x2
  p2.loop1@2:0  cnot  control x0  target x3
  p2.loop1@3:0  cnot  control x0  target x4
  p2.loop1@4:0  cnot  control x0  target x5
  barrier
\end{lstlisting}
\caption{Records of the two phases.}
\label{fig:ghz-record}
\end{subfigure}
\caption{Phase records. The syntax of a record and the two records of the GHZ program.}
\label{fig:ghz-compiled}
\end{figure}

Figure~\ref{fig:record-grammar} gives the syntax of a phase record.
An operation carries an identifier, its gate, its operands with their roles, and the classical parameters the host evaluated.
A region is a single region with its operations or a loop with its iteration space and the operations of each iteration.
A phase holds the regions that ran up to a barrier.
The record of a program lists the objects it declared with their sizes, followed by its phase records in order.
Region order, iteration indices, and positions within units of work give the sequential order of \S\ref{sec:lang:semantics}.
Figure~\ref{fig:ghz-record} shows the two records of the GHZ program, a single region with one Hadamard and a loop with five CNOTs.

The compiled program produces the record as it runs.
Clang lowers the OpenMP constructs as usual, and the \qsm pass preserves loop and iteration identities for recording.
\qsm takes the programmer's OpenMP annotations as given and infers no parallelism of its own.
The annotations decide how much work the runtime sees at once and never change the result of the program.
The runtime library follows the host's OpenMP runtime calls and closes each phase record at its barrier.
The backend derives each operand's access mode from its gate and role (\S\ref{sec:lang:semantics}) and plans per-QPU operation lists (\S\ref{sec:runtime:planning}).

%% file: tex/algorithm.tex
\section{\qsm Runtime Execution}
\label{sec:runtime}

The runtime takes the phase records of \S\ref{sec:lang:recording} through three stages (Figure~\ref{fig:qsm-overview}).
This section presents each stage with its output for the GHZ example of Figure~\ref{fig:ghz-program}.

\begin{figure}[t]
\centering
\begin{subfigure}{\linewidth}
\centering
\includegraphics[width=0.96\linewidth]{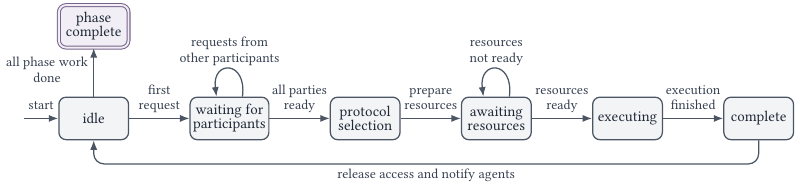}
\caption{Schematic controller processing stages.}
\label{fig:controller-states}
\end{subfigure}
\par\vspace{3pt}
\begin{subfigure}{\linewidth}
\centering
\includegraphics[width=\linewidth]{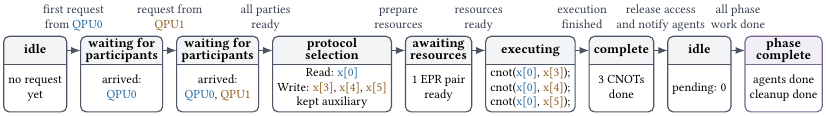}
\caption{Illustrative GHZ execution for the placement in Figure~\ref{fig:ghz-program}.}
\label{fig:ghz-runtime-trace}
\end{subfigure}
\caption{\qsm runtime processing flow and a GHZ execution. Blue denotes QPU~0 and its qubits. Orange denotes QPU~1 and its qubits.}
\Description{The upper panel gives a schematic processing flow using rounded boxes for controller stages. The waiting stage collects corresponding requests from all participating QPU agents before protocol selection. The lower panel uses two-compartment boxes, with a stage title above its concrete execution data or CNOT code. It follows the three remote CNOTs of the six-qubit GHZ example through requests from both QPUs, preparation of one auxiliary with one EPR pair, execution, access release, and phase completion. Blue marks QPU0 and its qubits, and orange marks QPU1 and its qubits.}
\label{fig:controller-automaton}
\end{figure}

\subsection{Phase Planning}
\label{sec:runtime:planning}

The planner reads one phase record and the fabric of the run.
Previously unplaced objects receive a home QPU at their first use, which we call first touch, and the planner prefers a QPU that has room and already holds the other operands of that use.
Objects that already have a home keep it during planning, and later moves by teledata are decided by the controller.
When an object has multiple partners on one remote QPU, the planner rewrites its CNOT-RZ-CNOT groups into read-like RZ and CP gates for auxiliary reuse.

With the placements fixed, the planner identifies every operation whose operands span two QPUs and marks each object those operations use as \emph{managed} for the phase.
Managed objects are the shared qubits of Figure~\ref{fig:qsm-overview}.
The planner recomputes this set for each phase, so an object can be managed in one phase and unmanaged in the next.
Every operation then falls into one of three classes.
\begin{itemize}
    \item \textbf{Local.} All operands are on one QPU and none is managed, so the agent executes the operation directly.
    \item \textbf{Managed local.} All operands are on one QPU and at least one is managed.
    If every managed operand is read-like, the agent executes the operation directly and notifies the controller.
    Otherwise, including measurements, the agent requests the operation from the controller.
    \item \textbf{Remote.} Operands are on different QPUs, so every QPU holding an operand lists the operation and requests it from the controller.
\end{itemize}
For each managed object the planner also lists the operations that access it with their access modes, in the sequential order of \S\ref{sec:lang:semantics}.
Figures~\ref{fig:ghz-qpu-0} and~\ref{fig:ghz-qpu-1} show the result for phase~2 of the GHZ example.
The two local CNOTs are managed local and only read $x[0]$, the three remote CNOTs appear in both lists, and the access list of $x[0]$ holds five read-like entries.
The lists fix which agent submits each request and the order of conflicting accesses.
They leave the execution site and the protocol of every remote operation open.

Planning runs ahead of execution.
While one phase executes, the planner prepares the next phases from the records the host has already produced, and the controller uses these plans for teledata, entanglement pre-generation, and auxiliary reuse.
Lookahead stops after a phase containing measurements or when placement must wait for capacity.

\subsection{Controller Execution}
\label{sec:runtime:controller}

The controller moves each request through the stages of Figure~\ref{fig:controller-states}.
It keeps the home QPU of every object, the access list of every managed object with its current holders, the live auxiliaries, and the stage of every request.
Figure~\ref{fig:ghz-runtime-trace} follows the three remote CNOTs of the GHZ example through the stages.
The controller handles requests, device completions, and timers one at a time, and device work runs asynchronously while it serves other requests.

\paragraph{Waiting for participants.}
The first request for a coordinated operation creates its entry at the controller.
A remote operation has one participant per QPU that holds an operand, and the entry waits until every participant has submitted its request.
In the GHZ example both QPUs hold an operand of each remote CNOT, so each entry waits for two requests.

\paragraph{All parties ready.}
A request leaves the waiting stage once every participant has arrived and the \emph{access rule} holds for each managed operand.
The access rule states that a read-like access waits for every earlier write-like access to the object, and a write-like access waits for every earlier access.
The controller checks the complete access lists, so a request cannot overtake an earlier conflicting operation whose request has not yet arrived.
Compatible read-like holders coexist.
The five accesses to $x[0]$ in the GHZ example all read, so none waits for another.

\paragraph{Execution site and protocol selection.}
The controller now chooses an execution QPU and a realization.
The \emph{realization rule} states that a gate whose write-like operands already share a QPU executes on that QPU.
Otherwise the controller compares the feasible sites by the EPR cost of moving operands there and of the remaining remote accesses of the phase, where moving a $k$-qubit object over $h$ hops costs $kh$ pairs.
For gates with only read-like operands, feasible sites with reusable auxiliaries take priority.
A gate with one remote read-like operand uses telegate, and an auxiliary kept from an earlier operation serves that operand without another pair when one exists.
A gate whose write-like operand is remote from the execution site uses teledata.
Teledata is also chosen when the known remaining accesses of an object would otherwise need repeated entanglement setup and their partner objects all reside at one destination.
Compatible requests from different units of work that share a read-like operand and have write-like targets on two or more QPUs form a GHZ-fanout batch, and consecutive CNOTs in one unit of work that share a remote target form a shared-target batch.
A GHZ-fanout batch is fixed when all its members are ready or when a deadline estimated from the accesses ahead of the missing members expires.
In the GHZ example the three CNOTs have their write-like targets on QPU~1 and their shared read-like control on QPU~0, so the controller selects telegate at QPU~1 with one auxiliary for all three.

\paragraph{Awaiting resources.}
The controller reserves communication qubits and prepares entanglement without holding any access permission.
Entanglement pre-generation prepares EPR pairs for auxiliary creation and teledata before operations are ready, using known operand homes in the current and planned later phases.
The controller claims a pre-generated pair when available and otherwise requests generation.
Ready requests take priority over pre-generation.
Each logical operation has at most one preparation or execution attempt in flight.
Once the resources are ready, the controller rechecks operand locations and acquires every required access permission atomically.
If the prepared attempt is no longer valid, it releases the resources and retries from the current state.

\paragraph{Executing.}
The controller dispatches the realization to the agents.
For telegate and GHZ-fanout a cat-entangler entangles the auxiliary with the object, and the gates then execute at the auxiliary's QPU.
For teledata the controller holds exclusive access to the moving object, teleports its qubits one at a time, and commits the new location before releasing the source.
Before the move the controller fences the object at its source, and the source agent holds every operation on it until the move commits or is cancelled.
After the commit both agents update their object maps, and an operation that the source agent would have executed directly is submitted to the controller instead when its operand has left.
A shared-target batch holds exclusive access to its target and executes its gates in declared order.

\paragraph{Complete.}
The controller records completion, releases the operation's access permissions, and notifies the participating agents.
After a telegate or fanout it can keep the auxiliary as a read-like holder of the object for later compatible accesses.
The \emph{retirement rule} states that an auxiliary is retired before any write-like access to its object, before the object moves by teledata, and when its communication memory is needed elsewhere.
Retiring measures the auxiliary in the X basis and applies a Z correction to the object, which disentangles the two~\cite{Eisert2000}.
Retirement plays the role of invalidation in classical DSM.
An auxiliary survives a barrier when a recorded later phase reads the object through that auxiliary before any write-like access to it.
At the final barrier, the controller retires all remaining auxiliaries before reporting program completion.
The phase completes only after every agent has finished its list and all controller and device work for that phase has completed.

\paragraph{Multiple programs.}
Several programs can run on one fabric at once, each with its own objects, access lists, and phases.
A program is admitted when the fabric has enough free data qubits, its objects are placed by first touch among the qubits that are free, and it starts executing as soon as it is admitted.
One controller serves the requests of all programs and lets ready requests go before pre-generation.
The controller grants each protocol step all its required resources together or none.
When another program needs a communication qubit, the controller retires auxiliaries that have no remaining readers first.

\paragraph{Preserving program semantics.}
The access rule keeps conflicting managed accesses in sequential order, and the realization and retirement rules reorder only compatible operations and retire every auxiliary before an incompatible access.
These are the executions Theorem~\ref{thm:correctness} refers to.

\subsection{QPU Execution}
\label{sec:qpu-exec}

Each agent runs its operation list.
Two operations conflict as \S\ref{sec:lang:semantics} defines.
An operation waits only for the earlier operations it conflicts with, and the rest run in parallel.
Local operations and managed local operations whose managed operands are all read-like execute without a controller request.
For other managed operations and for remote operations, the agent submits a request, carries out the protocol steps of the job the controller sends back, and marks the operation complete when the controller notifies it.
An agent reports phase completion after all its operations have finished.

%% file: tex/implementation.tex
\section{Implementation}
\label{sec:impl}

The \qsm implementation consists of a compiler pass, a runtime library, and the runtime backend of \S\ref{sec:runtime}.
The pass is 340 lines of C++ loaded into Clang~22 after OpenMP lowering and preserves work-sharing loop bounds and iteration identities for recording.
The runtime library is 1.2k lines of C that implement the interface of Figure~\ref{fig:qsm-syntax}, follow the calls the host makes into the OpenMP runtime, and write the phase records.
The backend is 31.4k lines of C that implement the planner, the controller, and the agents, with a Python binding through which a simulation drives it.

SeQUeNCe~\cite{Wu2021SeQUeNCe} simulates the devices and links of a DQC system, and a program drives it through its Python interface.
We implement a Python driver of 10.2k lines that translates the per-QPU operations and protocol steps of the runtime into SeQUeNCe operations.
The C runtime submits these operations through callbacks, and the driver schedules them on SeQUeNCe's timeline and returns completion events.
Each program is compiled once, run once to record its phases, and replayed on SeQUeNCe, where the runtime plans and executes the records as \S\ref{sec:runtime} describes.
Runtime analysis, planning, and control are timed during replay and charged on the same simulated timeline as quantum execution.

We execute QuComm plans on the same SeQUeNCe device and network models as \qsm.
We port its planner from Python to C, so its planning time is measured on the same footing as the C runtime of \qsm.
We check on six benchmarks that the port produces the same plans as the original planner.
We also check compiled \qsm circuits against their benchmark circuits.
When simulating the full quantum state, we validate baseline plans by comparing unitary operators up to eight qubits and outputs on selected input states at larger sizes.
Large-circuit checks verify logical gates and their dependencies.
We also compare the final logical states produced by \qsm and QuComm with direct circuit execution on the same inputs.
Additional nonzero-input checks cover both systems.

%% file: tex/example.tex
\section{Evaluation}
\label{sec:case}

We evaluate \qsm on the six benchmarks of Table~\ref{tab:benchmarks}.
We execute \qsm programs on SeQUeNCe, a discrete-event quantum-network simulator.
We measure end-to-end completion time and report EPR-pair consumption to show where the time savings come from.
We also run multiple programs at the same time to show how \qsm shares QPU and network resources.

\subsection{Experimental Setup}
\label{sec:performance}

\paragraph{Simulation setting.}
Our host machines are CloudLab~\cite{Duplyakin2019CloudLab} servers with two Intel Xeon E5-2600 v2 processors each, running Linux 6.8.
We use SeQUeNCe 1.2.0~\cite{Wu2021SeQUeNCe} with its DQC network model, which separates data and communication qubits.
Its discrete-event model captures probabilistic entanglement generation, retries, and contention for communication resources, allowing us to measure their effects on program completion time.

\paragraph{Baseline.}
We compare against QuComm~\cite{Wu2023QuComm}.
QuComm optimizes collective communication across multiple QPUs.
We choose this static compiler to test whether runtime decisions improve on static plans for the same communication patterns.
We use the implementation released by \citet{Yun2026IRIS}.
QuComm takes the placement as input.
In the single-program experiments both systems start from the same placement, produced by first touch (\S\ref{sec:runtime}).
Completion time counts each system's mapping and planning.
In Table~\ref{tab:single-performance} QuComm runs the first-ranked plan of a search over its planning options, and the search is part of its one-time planning time.
Appendix~\ref{app:iris} also compares \qsm with IRIS~\cite{Yun2026IRIS} and the DQC stack of \citet{Andreesen2026DQC}, each with the mapper it ships with and its own compiler.

\begin{table}[t]
\centering
\small
\caption{Benchmarks.}
\label{tab:benchmarks}
\begin{tabular}{@{}llrrrrr@{}}
\toprule
Benchmark & Application & Qubits & Phases & Units of work & Operations & Two-qubit \\
\midrule
QFT  & factoring, phase estimation & 12 & 1  & 12    & 143   & 66   \\
QAOA & combinatorial optimization  & 12 & 2  & 100   & 300   & 200  \\
BV   & oracle algorithms           & 12 & 1  & 11    & 11    & 11   \\
RCA  & arithmetic                  & 11 & 7  & 7     & 154   & 73   \\
Shor & factoring                   & 10 & 28 & 56    & 56    & 37   \\
MCTR & multi-control circuits      & 8  & 24 & 24    & 360   & 144  \\
\bottomrule
\end{tabular}
\end{table}

\paragraph{Benchmarks.}
Table~\ref{tab:benchmarks} lists the six workloads, which cover different access patterns and amounts of parallel work.
We use benchmark circuits from AutoComm~\cite{Wu2022AutoComm} and QASMBench~\cite{Li2023QASMBench} and implement the order-finding core of Shor's algorithm ourselves.
Both systems execute equivalent logical circuits for each workload.
QFT and BV test reuse of shared controls, QAOA tests communication across random qubit pairs, RCA and MCTR test chains of dependent gates, and Shor combines controlled arithmetic with an inverse QFT.

\paragraph{Network setting.}
We use two directly connected QPUs with six data qubits and two communication qubits per QPU.
We use parameters from the trapped-ion DQC experiment of \citet{Main2025Distributed}, which we call the trapped-ion setting.
We choose it because its separate network and circuit qubits match our communication and data qubits.
Remote gates wait for a signal confirming that entanglement has been generated.
Each entanglement attempt takes 1168\,ns and succeeds with probability $1.41\times 10^{-4}$.
Attempts run in 200\,$\mu$s windows separated by 2.254\,ms of ion cooling, and the two communication qubits of a QPU share its cooling windows.
Our simulation models both the attempts and the cooling windows.
The resulting mean EPR-generation time is 103\,ms.
Two-qubit gates take about 60\,$\mu$s~\cite{Main2025Multipartite} and mid-circuit measurements take 500\,$\mu$s~\cite{Main2025Distributed}, and we use a representative 10\,$\mu$s for single-qubit gates.
This setting tests \qsm under long and unpredictable waits for entanglement.

\paragraph{Program metrics.}
A quantum program runs for many shots.
QuComm maps and plans once before the first shot, and \qsm maps once and plans phase by phase in every shot.
We report completion time per shot for a job of 1000 shots.
It is the time of one execution, which includes \qsm's planning, plus one thousandth of the one-time mapping and planning time.
\qsm's mapping takes 0.04 to 0.12\,ms per program, and QuComm's planning takes 0.7 to 117\,ms.
We also report completion time and EPR-pair consumption as means over ten simulation seeds.
Completion time includes initial mapping and classical processing at the runtime controller and QPUs as well as quantum execution and network waits.
Table~\ref{tab:single-performance} also splits completion time into quantum time and classical time.
Quantum time covers gate execution and waits for entanglement.
Classical time covers the rest, which is spent on mapping, planning, and execution control.
Classical work that runs during a gate or a wait for entanglement counts as quantum time.
Final measurements and classical postprocessing are outside the timed region.
The input circuits are fixed across seeds.

\begin{table}[!t]
\centering
\small
\caption{Completion time (ms) and EPR pairs per shot under the trapped-ion setting.
The average covers the six programs and uses unrounded times.}
\label{tab:single-performance}
\begin{tabular}{@{}llrrrr@{}}
\toprule
Benchmark & System & Classical & Quantum & Total & EPR \\
\midrule
\multirow{2}{*}{QFT}
 & \qsm     & 0.76 & 383 & \textbf{383} & 6 \\
 & QuComm   & 0.83 & 1113 & 1113 & 11 \\
\midrule
\multirow{2}{*}{QAOA}
 & \qsm     & 0.58 & 677 & \textbf{677} & 10 \\
 & QuComm   & 4.55 & 6355 & 6359 & 61 \\
\midrule
\multirow{2}{*}{BV}
 & \qsm     & 0.14 & 169 & \textbf{169} & 1 \\
 & QuComm   & 0.15 & 241 & 242 & 2 \\
\midrule
\multirow{2}{*}{RCA}
 & \qsm     & 0.75 & 243 & 244 & 2 \\
 & QuComm   & 0.51 & 244 & 244 & 2 \\
\midrule
\multirow{2}{*}{Shor}
 & \qsm     & 0.39 & 346 & \textbf{347} & 4 \\
 & QuComm   & 0.80 & 1111 & 1112 & 11 \\
\midrule
\multirow{2}{*}{MCTR}
 & \qsm     & 0.78 & 421 & \textbf{421} & 5 \\
 & QuComm   & 2.52 & 3136 & 3138 & 32 \\
\midrule
\multicolumn{2}{@{}l}{Avg.\ reduction by \qsm vs.\ QuComm}   & & & \textbf{56.8\%} & \\
\bottomrule
\end{tabular}
\end{table}

QuComm receives each circuit as CNOTs and single-qubit gates.
Its implementation accepts no other two-qubit gate, and the decomposition fixes which qubit of each gate is the control.
\qsm shares entanglement from the access modes alone.
It sees each CNOT-RZ-CNOT group as one controlled-phase gate, which reads both of its qubits, so one auxiliary serves every compatible remote gate of a qubit at one remote QPU.
We answer three questions.

\paragraph{\textbf{\textup{RQ1. How much does \qsm save on single programs?}}}
Under the trapped-ion setting \qsm reduces completion time by 56.8\% on average compared with QuComm.
The largest gain reaches $9.39\times$ on QAOA.
Classical time stays below 5\,ms for both systems, so the differences in completion time are differences in quantum time, which is dominated by waits for entanglement.
These gains come from communication reuse.
QuComm reuses entanglement within the communication blocks it finds in a circuit, and the access modes make reuse the default across gates and phases.
\qsm uses fewer EPR pairs than QuComm on nearly every benchmark, up to $6.4\times$ fewer.
The runtime reaches these counts in every shot with no search over plans.
It reads the mode of each access from its gate, keeps an auxiliary while the next accesses to its object are read-like, and retires it before the first write-like access.
Our ablation in Table~\ref{tab:ablation} shows that retiring each auxiliary after completion makes QFT and QAOA $5.76\times$ and $4.32\times$ slower.
Entanglement generation is random, and completion time varies across seeds by more than two orders of magnitude.
Both systems run the same ten seeds, and \qsm is faster on every seed of QFT, QAOA, BV, Shor, and MCTR, and within 2\% of QuComm on every seed of RCA.
Appendix~\ref{app:iris} shows the same lead in EPR pairs over IRIS and the stack of Andreesen et al.
Even with their mapping and compilation time left out, \qsm reduces completion time by 56.1\% on average compared with IRIS and by 66.6\% compared with the stack of Andreesen et al.

\begin{figure}[t]
\centering
\includegraphics[width=\linewidth]{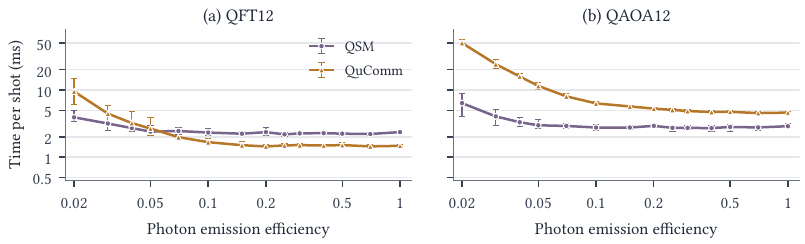}
\caption{Mean completion time as entanglement generation slows.
The time per pair grows from 1.4\,$\mu$s at efficiency 1.0 to 851\,$\mu$s at 0.02.
Bars show the minimum and maximum over ten seeds.}
\Description{Two line plots on log axes compare completion times for QFT12 and QAOA12 as the photon emission efficiency falls from 1.0 to 0.02.
QSM has the lowest mean completion time on QAOA12 at every plotted efficiency and on QFT12 at efficiencies of 0.05 and below.}
\label{fig:entanglement-sweep}
\end{figure}

\paragraph{\textbf{\textup{RQ2. What happens when entanglement generation is slow?}}}
\qsm's lead grows as pairs get slower.
Figure~\ref{fig:entanglement-sweep} uses the two-QPU fabric with SeQUeNCe's default component parameters.
These parameters generate a pair in 1.4\,$\mu$s at a photon emission efficiency of 1.0 and set gate times of 20 and 250\,ns.
We lower the photon emission efficiency of the communication memories from 1.0 to 0.02.
A lower efficiency needs more attempts per entangled pair, so the time per pair rises from microseconds toward the trapped-ion setting's milliseconds.
On QAOA \qsm leads at every efficiency and finishes $7.9\times$ faster at 0.02.
On QFT \qsm takes the lead once a pair takes about 0.1\,ms and finishes $2.4\times$ faster at 0.02.

\begin{table}[t]
\centering
\small
\caption{\qsm with the fixed split, the packed placement, and first touch under the trapped-ion setting.
Each cell shows the time per round (ms) and the EPR pairs per round.}
\label{tab:placement}
\begin{tabular}{@{}l r@{\ /\ }l r@{\ /\ }l r@{\ /\ }l@{}}
\toprule
Workload & \multicolumn{2}{c}{Fixed split} & \multicolumn{2}{c}{Packed} & \multicolumn{2}{c}{First touch} \\
\midrule
3$\times$BV20 & 168 & 3 & 19.5 & 0.14 & 19.5 & 0.14 \\
QFT, QAOA, RCA & 892 & 22.1 & 92.1 & 1 & \textbf{70.6} & 0.73 \\
\bottomrule
\end{tabular}
\end{table}

\paragraph{\textbf{\textup{RQ3. Which run-time decisions pay off when programs share a fabric?}}}
We run two workloads in which three programs share two QPUs.
The first runs three identical 20-qubit BV programs on QPUs with 30 data qubits and two communication qubits each, and the second runs QFT, QAOA, and RCA on QPUs with 18 data qubits and three communication qubits each.
Each program runs its shots back to back, ten for BV and three for the others.
We call the makespan divided by the shots per program a round, and Table~\ref{tab:placement} reports the time and the EPR pairs per round.
The makespan includes each program's one-time mapping cost.
We compare three placements.
The fixed split divides each program as evenly as possible between the QPUs, and it is the placement Appendix~\ref{app:multi-program} gives QuComm.
The packed placement puts a program whole on the QPU with the most free data qubits when it fits there and splits it otherwise.
First touch (\S\ref{sec:runtime}) admits every shot as a job and places it on the data qubits that are free when it starts.
With the fixed split every program communicates, and a round of QFT, QAOA, and RCA takes 892\,ms.
The packed placement brings the round to 92\,ms with one EPR pair.
First touch brings it to 71\,ms with 0.73 pairs, because the later shots of the split program land on data qubits that the other programs have released.
For the BV workload the packed placement and first touch both take 19.5\,ms per round against 168\,ms with the fixed split.
Placement is the decision that matters on a shared fabric, and \qsm makes it at run time for every shot with no plan to rebuild.
Auxiliary retention matters as well.
With the fixed split, retiring each auxiliary after completion raises EPR use by $4.1\times$ and makes the three different programs $3.8\times$ slower (Appendix~\ref{app:ablation}).

\subsection{Case Studies}
\label{sec:case-studies}
We use QFT and RCA to illustrate two representative access patterns behind these results.
QFT shows how compatible read-like accesses expose parallel work and entanglement reuse.
RCA shows how one auxiliary serves a chain of ordered gates and retires before the write that ends the chain.

\subsubsection{Quantum Fourier Transform}
The quantum Fourier transform (QFT) maps each computational-basis state to a uniform superposition whose relative phases encode the input's basis index~\cite{NielsenChuang2010}.
It is a key component in many quantum algorithms, including Shor's algorithm for integer factorization.
Figure~\ref{fig:qft-program-circuit} illustrates a \qsm formulation of the no-swap QFT using Hadamard gates and work-sharing loops of controlled-phase gates, together with its corresponding $n$-qubit circuit.
The evaluation runs the benchmark circuit of Table~\ref{tab:benchmarks} as one phase, and the formulation here places barriers around each Hadamard.

\begin{figure}[t]
\captionsetup{font=footnotesize,labelfont=sf,textfont=sf,skip=3pt}
\captionsetup[subfigure]{font=scriptsize,labelfont=sf,textfont=sf,skip=2pt}
\centering
\begin{subfigure}[t]{0.49\linewidth}
\vspace{0pt}
\begin{lstlisting}[
  language=QSMC,
  basicstyle=\ttfamily\fontsize{6}{6}\selectfont\color{QsmDefaultText},
  columns=fullflexible,
  aboveskip=0pt,
  belowskip=0pt
]
qubit **x = qsm_qarray("x", N);
#pragma omp target device(quantum_device())
#pragma omp parallel
{
  for (int i = 0; i < N; ++i) {
    #pragma omp single
    h(x[i]);
    #pragma omp for
    for (int j = i + 1; j < N; ++j)
      cp(x[j], x[i], PI / (1 << (j - i)));
  } }
\end{lstlisting}
\caption{QFT in \qsm.}
\label{fig:qft-program}
\end{subfigure}
\hfill
\begin{subfigure}[t]{0.49\linewidth}
\vspace{0pt}
\centering
\makebox[\linewidth][r]{\resizebox{0.90\linewidth}{!}{%
$\Qcircuit @C=0.45em @R=1.35em {
  \lstick{x[0]} & \gate{H} & \gate{R_2} & \push{\cdots}\qw & \gate{R_{n-1}} & \gate{R_n} & \qw & \qw & \qw & \qw & \qw & \qw & \qw & \qw & \qw \\
  \lstick{x[1]} & \qw & \ctrl{-1} & \qw & \qw & \qw & \gate{H} & \push{\cdots}\qw & \gate{R_{n-2}} & \gate{R_{n-1}} & \qw & \qw & \qw & \qw & \qw \\
  \lstick{\vdots} & & & \push{\vdots} & & & & \push{\vdots} & & & \push{\ddots} & & & & \\
  \lstick{x[n-2]} & \qw & \qw & \qw & \ctrl{-3} & \qw & \qw & \qw & \ctrl{-2} & \qw & \push{\cdots}\qw & \gate{H} & \gate{R_2} & \qw & \qw \\
  \lstick{x[n-1]} & \qw & \qw & \qw & \qw & \ctrl{-4} & \qw & \qw & \qw & \ctrl{-3} & \push{\cdots}\qw & \qw & \ctrl{-1} & \gate{H} & \qw
}$}}
\caption{$n$-qubit QFT circuit without final SWAPs, with $R_k=\operatorname{diag}(1,e^{2\pi i/2^k})$.}
\label{fig:qft-circuit}
\end{subfigure}
\caption{The structured QFT program and its logical circuit.}
\label{fig:qft-program-circuit}

\par\medskip
\begin{subfigure}[t]{0.49\linewidth}
\vspace{0pt}
\begin{lstlisting}[
  language=QSMC,
  basicstyle=\ttfamily\fontsize{6}{6}\selectfont\color{QsmDefaultText},
  columns=fullflexible,
  aboveskip=0pt,
  belowskip=0pt
]
qubit **x = qsm_qarray("x", N - 1);
int t = 2 * ((N - 4) / 2);
#pragma omp target device(quantum_device())
#pragma omp parallel
{ for (int b = 0; b <= t; b += (b == 0 ? 4 : 2)) {
    #pragma omp single
    { int e = b + (b == 0 ? 4 : 2);
      for (int s = b; s <= t && s < e; s += 2)
        FWD(x, s);
      if (e > t) cnot(x[t], x[t + 1]);  } }
  for (int b = t; b > 0; b -= (b <= 4 ? 4 : 2)) {
    #pragma omp single
    { int e = b - (b <= 4 ? 4 : 2);
      for (int s = b; s > 0 && s > e; s -= 2)
        BWD(x, s - 2); } } }
\end{lstlisting}
\caption{RCA sweeps in \qsm.}
\label{fig:rca-program}
\end{subfigure}
\hfill
\begin{subfigure}[t]{0.49\linewidth}
\vspace{0pt}
\centering
{\scriptsize Register-level circuit}\par\vspace{2pt}
\resizebox{0.90\linewidth}{!}{%
$\Qcircuit @C=0.45em @R=1em {
  \lstick{x} & \gate{F_0} & \gate{F_2} & \push{\cdots}\qw & \gate{F_t} & \gate{\mathrm{CX}_{t,t+1}} & \gate{B_{t-2}} & \push{\cdots}\qw & \gate{B_0} & \qw
}$}
\par\vspace{3pt}
\begin{minipage}[t]{0.48\linewidth}
\centering
{\scriptsize Forward stage $F_s$}\par\vspace{2pt}
{\scriptsize $\Qcircuit @C=1.2em @R=1.6em {
  \lstick{x[s]} & \qw & \targ & \ctrl{2} & \qw \\
  \lstick{x[s+1]} & \targ & \qw & \ctrl{1} & \qw \\
  \lstick{x[s+2]} & \ctrl{-1} & \ctrl{-2} & \targ & \qw
}$}
\end{minipage}\hfill
\begin{minipage}[t]{0.48\linewidth}
\centering
{\scriptsize Backward stage $B_s$}\par\vspace{2pt}
{\scriptsize $\Qcircuit @C=1.2em @R=1.6em {
  \lstick{x[s]} & \ctrl{2} & \targ & \ctrl{1} & \qw \\
  \lstick{x[s+1]} & \ctrl{1} & \qw & \targ & \qw \\
  \lstick{x[s+2]} & \targ & \ctrl{-2} & \qw & \qw
}$}
\end{minipage}
\caption{RCA circuit and repeated stages.}
\label{fig:rca-circuit}
\end{subfigure}
\caption{RCA program and circuit for $t\geq4$, with intermediate stages omitted.
\code{FWD(x,s)} and \code{BWD(x,s)} denote $F_s$ and $B_s$.
Toffoli gates are decomposed into elementary gates.}
\label{fig:rca-program-circuit}
\end{figure}

The transform in Figure~\ref{fig:qft-program-circuit} contains $n(n-1)/2$ controlled-phase gates.
The outer C loop expresses the iterations in order.
Iteration $i$ applies a Hadamard to $x[i]$, followed by CP operations between $x[i]$ and each $x[j]$ with $j>i$.
We place the Hadamard in \ompcode{omp single} so that it only executes once, and express the CP operations using \ompcode{omp for}, with one unit of work per iteration.
Implicit barriers separate each Hadamard from the CP loops before and after it, preserving the QFT gate order.

Within a CP phase, the iterations can be exposed as parallel work even though they share $x[i]$.
CP is diagonal on both operands, so both accesses are read-like under the semantics in \S\ref{sec:lang:semantics}, including $x[i]$ in the target position.
Every iteration shares $x[i]$ through a compatible read-like access and uses a distinct $x[j]$.
The CP operations therefore commute, and their logical result is independent of iteration order.
The runtime serves these iterations together through one auxiliary.
As in the GHZ example of \S\ref{sec:overview:ghz}, multiple CP gates at one remote QPU can share one entangled auxiliary for their common read-like operand.

\subsubsection{Ripple-Carry Adder}

A ripple-carry adder (RCA) adds binary numbers by propagating carries from lower to higher bit positions~\cite{Cuccaro2004RCA}.
Its reversible circuit uses a forward sweep to compute carries and a backward sweep to remove intermediate carry information while producing the sum bits.
Figure~\ref{fig:rca-program-circuit} shows the program and its logical circuit, with the repeated three-qubit stages expanded.

The program expresses the forward and backward sweeps as ordinary C loops over three-qubit stages.
Each forward stage $F_s$ applies two CNOTs from $x[s+2]$ to $x[s+1]$ and $x[s]$, followed by a Toffoli targeting $x[s+2]$.
The next stage starts from the carry on $x[s+2]$, so consecutive stages share that qubit.
After the CNOT at the turn, the backward stages execute in reverse order to restore the intermediate carry qubits and produce the sum bits.
The first two forward stages and the last two backward stages each share one \ompcode{single} region.

\qsm also reuses communication inside this ordered execution.
For example, the first two CNOTs in $F_s$ make read-like accesses to the same control $x[s+2]$ and write-like accesses to distinct targets.
When those targets are colocated on a QPU remote from the control, the gates can execute sequentially using one auxiliary for $x[s+2]$.
The subsequent Toffoli writes $x[s+2]$, and its elementary decomposition begins with a Hadamard on that qubit, so the runtime must retire the auxiliary before this write-like access.
RCA thus illustrates how access modes and auxiliary lifetimes enable communication reuse while preserving carry dependencies.

%% file: tex/discussion.tex
\section{Discussion}
\label{sec:discuss}

\paragraph{The shared-memory programming model.}
A \qsm program names logical objects and never names a QPU or a communication protocol.
This programming model leaves every communication decision to the runtime.
Static compilers fix these decisions in their plans before execution begins.
The access modes of \S\ref{sec:lang} make every such decision safe, and Theorem~\ref{thm:correctness} covers every execution the runtime selects.
Any new placement rule, batching policy, or auxiliary retention policy that follows the access, realization, and retirement rules of \S\ref{sec:runtime} inherits the theorem and needs no new correctness argument.
Entanglement reuse makes such policies resource-management decisions.
Keeping an auxiliary saves EPR preparation for later compatible accesses while occupying a communication qubit.
Waiting for more requests to join a fanout batch saves EPR pairs while delaying requests that are already ready.
The access list of a whole phase tells the runtime who will use an object next, so it makes these tradeoffs with that knowledge.

\paragraph{Centralized control.}
As programs grow and requests multiply, the centralized controller that makes these decisions can become a bottleneck.
Classical systems face the same tradeoff, and DevoFlow~\cite{Curtis2011DevoFlow} answers it by handling most flows locally and reserving centralized management for flows that require it.
\qsm applies selective coordination through its managed-object classification, direct execution of unmanaged local gates, and grouping of compatible operations.
Hawk~\cite{Delgado2015Hawk} sends jobs with short estimated runtimes through a distributed path and long ones through its central scheduler.
A quantum fabric offers no such estimate, because entanglement generation is probabilistic and the EPR pairs and communication qubits an operation needs are known only when it is ready.
\qsm plans upcoming phases while the current phase executes, so classical decision work is spread across the run.
Table~\ref{tab:single-performance} separates this classical time from quantum time.

\paragraph{Deciding in every shot.}
A static compiler plans once before the first shot, and \qsm plans communication again in every shot.
This costs classical time in every shot.
Under the trapped-ion setting this classical time stays below 1\,ms per shot on average.
The per-shot planning buys three things.
A program's placement takes at most 0.12\,ms, each shot lands on the data qubits that are free, and no plan is rebuilt when the placement changes.
Figure~\ref{fig:entanglement-sweep} shows when the cost is repaid.
On QFT \qsm takes the lead once a pair takes about 0.1\,ms, and a trapped-ion link takes 103\,ms per pair.

\paragraph{Next steps.}
All results come from simulation on SeQUeNCe.
The fabrics have two QPUs, and one controller serves the whole fabric in every case.
We plan to evaluate \qsm on larger fabrics with more QPUs.
If one controller cannot keep up there, groups of QPUs can be assigned to separate controllers to decentralize coordination.
Our device model can also include more physical limitations of real QPUs and quantum links.
We also plan to carry decisions from one shot to the next, to cut the classical time of later shots.

%% file: tex/conclusion.tex
\section{Conclusion}
\label{sec:conclu}

We presented \qsm, a shared-memory programming model that gives a program one logical quantum memory across QPUs.
\qsm carries the read and write distinction of shared memory over to quantum objects.
Whether a gate reads or writes an object follows from its unitary, and the runtime uses this distinction to decide object placement and movement, execution sites, communication protocols, and auxiliary reuse online from current resources.
We prove that every completed execution the runtime selects yields the same result as the sequential program.

Across six benchmarks, quantum-network simulations using parameters from a real trapped-ion DQC system show an average reduction in program completion time of 56.8\% compared with QuComm.
The average reduction is 56.1\% compared with IRIS and 66.6\% compared with the DQC stack of Andreesen et al.
When three programs share two QPUs, placement decided at run time frees two of them from remote communication.
These results establish shared quantum memory with runtime placement and communication management as an effective approach to distributed quantum execution.
Future work includes evaluating larger fabrics with decentralized controllers and modeling more physical limitations of real QPUs and quantum links.

%% file: tex/appendix.tex
\section{Correctness of Read-Like Sharing}
\label{app:proofs}

Each object $o$ has computational basis states $\ket{z}_o$, and $U_g$ acts as the identity outside $\mathrm{obj}(g) = R(g) \cup W(g)$.

\begin{lemma}
\label{lem:joint}
If $g$ is read-like on every object of a set $S$, then $U_g = \sum_z \ket{z}\!\bra{z}_S \otimes V_z$, where $z$ ranges over the joint basis values of $S$ and each $V_z$ is a unitary on $\mathrm{obj}(g) \setminus S$.
\end{lemma}

\begin{proof}
The read-like form of $U_g$ on each $o \in S$ makes $U_g$ commute with every basis projector of $o$, and therefore with every joint projector $P_z = \ket{z}\!\bra{z}_S$.
The projectors $P_z$ are orthogonal and sum to the identity, so $U_g = \sum_z P_z U_g P_z$.
Each term equals $\ket{z}\!\bra{z}_S \otimes V_z$ with $V_z := \bra{z}_S U_g \ket{z}_S$, and each $V_z$ is unitary because a block-diagonal unitary has unitary blocks.
\end{proof}

\begin{lemma}
\label{lem:commute}
If $g \mathrel{\sim} h$, then $U_g U_h = U_h U_g$, and therefore $\llbracket h\rrbracket\circ\llbracket g\rrbracket = \llbracket g\rrbracket\circ\llbracket h\rrbracket$.
\end{lemma}

\begin{proof}
Let $S = \mathrm{obj}(g) \cap \mathrm{obj}(h)$.
Compatibility makes both gates read-like on every object of $S$, so Lemma~\ref{lem:joint} gives $U_g = \sum_z \ket{z}\!\bra{z}_S \otimes A_z$ and $U_h = \sum_z \ket{z}\!\bra{z}_S \otimes B_z$.
Here $A_z$ and $B_z$ act on the disjoint sets $\mathrm{obj}(g) \setminus S$ and $\mathrm{obj}(h) \setminus S$, so they commute, and $U_g U_h = \sum_z \ket{z}\!\bra{z}_S \otimes A_z B_z = U_h U_g$.
\end{proof}

A measurement is write-like on its object, and two operations \emph{conflict} when they are not compatible or write the same result slot.

\begin{lemma}
\label{lem:schedule}
Every execution of a phase that preserves the sequential order of each conflicting pair yields the same final state and the same distribution of measurement outcomes as a sequential execution.
\end{lemma}

\begin{proof}
Let $g_1,\ldots,g_n$ be the operations in sequential order, and let $g_{\sigma(1)},\ldots,g_{\sigma(n)}$ be an execution that preserves the order of every conflicting pair.
Define its inversion count by
\[
  N(\sigma)=\bigl|\{(i,j)\mid 1\leq i<j\leq n,\ \sigma(i)>\sigma(j)\}\bigr|.
\]
We prove equivalence to the sequential execution by induction on $N(\sigma)$.
If $N(\sigma)=0$, the execution is already in sequential order.

Assume the claim holds for inversion count $k$, and consider an execution with $N(\sigma)=k+1$.
There is an adjacent inverted pair with $\sigma(r)>\sigma(r+1)$.
These operations cannot conflict, since the execution preserves the order of every conflicting pair.
If both are gates, they commute by Lemma~\ref{lem:commute}.
If either is a measurement, they act on disjoint objects and write distinct result slots, so exchanging them preserves the final state and the joint distribution of measurement outcomes.
Swapping this adjacent pair gives an order $\sigma'$ that still preserves every conflicting pair and satisfies $N(\sigma')=k$.
The swap preserves the execution's result, and the induction hypothesis makes $\sigma'$ equivalent to the sequential execution.
Thus the claim holds for $k+1$.
\end{proof}

The same conclusion holds when only the pairs in which one operation writes an object that both use execute in sequential order, provided the measurement outcomes are written to their result slots at the barrier in sequential order.
Associate each measurement outcome with the operation that produced it.
The adjacent-swap argument above preserves the joint distribution of these outcomes and the state conditioned on them, including the case of two measurements on disjoint objects that write the same result slot.
Writing the outcomes in sequential order then gives the same values in every result slot.

An \emph{auxiliary} $a$ of an object $c$ holds a copy of the basis value of $c$.
Telegate and GHZ-fanout create auxiliaries through the cat-entangling map $C_a$~\cite{Eisert2000,Yimsiriwattana2005} that sends $\ket{z}_c$ to $\ket{z}_c\ket{z}_a$.
Retiring $a$ measures it in the X basis with outcome $b$ and applies $Z^b$ to $c$.
Serving a gate $g$ at $a$ replaces its operand $c$ by $a$, and $a$ is a communication qubit outside $\mathrm{obj}(g)$ for every operation $g$ of the program.

\begin{lemma}
\label{lem:standin}
Let an interval of execution contain no write-like access to $c$, and let every read-like access to $c$ be served at $c$ or at an auxiliary of $c$.
Suppose each auxiliary $a$ starts in $\ket{0}_a$ before $C_a$ and that only the gates served at $a$ act on $a$ between $C_a$ and its retirement.
If every auxiliary is retired before the interval ends, the final state equals the state obtained by executing the same operations directly on $c$, for every measurement outcome.
\end{lemma}

\begin{proof}
A gate $g$ that is read-like on $c$ has $U_g = \sum_z \ket{z}\!\bra{z}_c \otimes V_z$, and serving it at $a$ applies $\sum_z \ket{z}\!\bra{z}_a \otimes V_z$.
On every state $C_a \ket{z}_c\ket{\phi} = \ket{z}_c\ket{z}_a\ket{\phi}$, both versions apply $V_z$ to $\ket{\phi}$, so serving $g$ at $a$ after $C_a$ equals applying $U_g$ before $C_a$.
Using the preceding identity, we move $C_a$ past each gate served at $a$ and replace that gate by its version on $c$.
Every other intervening operation commutes with $C_a$, since it leaves $a$ untouched and is diagonal on $c$ or does not act on $c$.
Once $C_a$ immediately precedes the retirement of $a$, outcome $b$ maps $\sum_z \ket{z}_c\ket{\phi_z}$ to $\sum_z (-1)^{b \cdot z}\ket{z}_c\ket{\phi_z}$ up to normalization, and $Z^b$ removes every sign.
Repeating this argument for each auxiliary yields direct execution on $c$.
\end{proof}

\paragraph{Auxiliaries of auxiliaries.}
GHZ-fanout trees and multi-hop chains create an auxiliary $a_2$ from an auxiliary $a_1$ of $c$ instead of from $c$.
Until $a_1$ is retired, the state of $c$ and $a_1$ stays in the cat subspace spanned by the states $\ket{z}_c\ket{z}_{a_1}$, because nothing in the interval writes $c$ and every gate served at $a_1$ is read-like on $a_1$.
On this subspace, $C_{a_2}$ controlled by $a_1$ equals $C_{a_2}$ controlled by $c$, since both send $\ket{z}_c\ket{z}_{a_1}\ket{0}_{a_2}$ to $\ket{z}_c\ket{z}_{a_1}\ket{z}_{a_2}$.
Likewise the retirement correction $Z^b$ applied to $a_1$ equals $Z^b$ applied to $c$, since both multiply $\ket{z}_c\ket{z}_{a_1}$ by $(-1)^{b \cdot z}$.
A tree or chain that creates and retires each auxiliary before its parent is retired therefore acts as if every auxiliary were created from $c$ and corrected on $c$, so it reduces to Lemma~\ref{lem:standin}.

\paragraph{Shared-target batches.}
Consecutive CNOTs with a common target can be rewritten to expose read-like accesses using $\mathrm{CNOT}(x,t) = H_t\, \mathrm{CZ}(x,t)\, H_t$.
Explicitly, a batch $\mathrm{CNOT}(x_1,t), \dots, \mathrm{CNOT}(x_m,t)$ whose controls share a QPU remote from $t$ equals $H_t \prod_i \mathrm{CZ}(x_i,t)\, H_t$, because $H_t H_t = I$.
The runtime applies $H_t$, after which each CNOT becomes $\mathrm{CZ}(x_i,t)$, which is diagonal and hence read-like on $t$.
It creates an auxiliary $a$ of $t$ at the controls' QPU, serves every $\mathrm{CZ}(x_i,t)$ at $a$, retires $a$, and applies $H_t$ again.
Between the two Hadamards no operation writes $t$, so Lemma~\ref{lem:standin} shows that serving the CZs at $a$ equals applying them to $t$ directly.

\begin{proof}[Proof of Theorem~\ref{thm:correctness}]
The reductions above handle auxiliary trees and shared-target batches.
Let $A_c$ be the live auxiliaries of a $k_c$-qubit object $c$.
Define
\[
 E=\bigotimes_c E_{A_c}
 \qquad
 E_{A_c}\ket{z}_c=\ket{z}_c\bigotimes_{a\in A_c}\ket{z}_a.
\]
Initially no auxiliaries are live, so $E_0=I$ and the physical and logical states coincide.
Let $\widetilde U_g$ be $U_g$ with each remote read-like operand served at an auxiliary.
Lemma~\ref{lem:joint} gives
\[
 \widetilde U_g E=EU_g
 \qquad\text{when } A_c=\varnothing\text{ for every }c\in W(g).
\]
Creating a fresh auxiliary $a$ gives $C_aE_{A_c}=E_{A_c\cup\{a\}}$.
For $b\in\{0,1\}^{k_c}$ the corrected X-measurement map is $R_{a,b}=Z_c^b\,{}_a\!\bra{b}H_a^{\otimes k_c}$ with $Z_c^b=\bigotimes_{j=1}^{k_c}Z_{c_j}^{b_j}$.
Thus retirement satisfies
\[
\begin{aligned}
 R_{a,b}E_{A_c}\ket{z}_c
 &=2^{-k_c/2}(-1)^{b\cdot z}Z_c^bE_{A_c\setminus\{a\}}\ket{z}_c\\
 &=2^{-k_c/2}E_{A_c\setminus\{a\}}\ket{z}_c.
\end{aligned}
\]
For normalized states conditioned on measurement outcomes these identities preserve $\ket{\Psi_t}=E_t\ket{\psi_t}$ by induction over gates and auxiliary creation and retirement.
Here $\ket{\psi_t}$ is the state of the direct logical execution in the selected order.
Write-like accesses first retire their objects' auxiliaries.
Measurements therefore act directly on those objects and have the same outcome probabilities since $E_t^\dagger E_t=I$.
A barrier acts as $I$ on the quantum state so the invariant holds across phases.
At program completion all auxiliaries have retired and $E_{\mathrm{final}}=I$.
Teleportation~\cite{Bennett1993} preserves the logical state.
Lemma~\ref{lem:schedule} applied to each phase then gives the final state and measurement distribution of a sequential execution.
\end{proof}

\section{Placement and Multi-Program Execution}
\label{app:multi-program}

We run three programs together on two directly connected QPUs and study how placement affects their completion time.
The \emph{fixed split} divides each program as evenly as possible between the QPUs.
The \emph{packed placement} puts a program whole on the QPU with the most free data qubits when it fits there, and splits it as the fixed split does otherwise.
\emph{First touch} is the rule of \S\ref{sec:runtime}, applied to the data qubits that are free at each request.
All programs arrive at time zero, and each program runs its shots back to back.
We report the makespan divided by the shots per program, the round of RQ3, and the EPR pairs consumed in a round.
QuComm plans each program separately for the fixed split.
Its plans then run together on the same QPUs.
A communication block starts after its dependencies finish and its communication qubits are free.
It holds those qubits until it finishes.

\paragraph{Three BV programs.}
We submit three independent 20-qubit BV programs.
Each QPU has 30 data qubits and two communication qubits.
BV provides a simple workload for comparing multi-program completion time.
The fixed split places ten qubits of each program on each QPU, so all three programs need remote quantum communication.
Each program runs ten shots.

\paragraph{Different programs.}
We next run QFT, QAOA, and RCA with 12, 12, and 11 qubits.
Each QPU has 18 data qubits and three communication qubits.
Each program runs three shots.

Table~\ref{tab:multi-performance} reports means over ten simulation seeds under the trapped-ion setting.

\begin{table}[H]
\centering
\small
\caption{Three programs sharing two QPUs with the fixed split under the trapped-ion setting.
Each cell shows the time per round (ms) and the EPR pairs per round.}
\label{tab:multi-performance}
\label{tab:different-programs}
\begin{tabular}{@{}ll r@{\ /\ }l@{}}
\toprule
Workload & System & \multicolumn{2}{c}{Time / EPR} \\
\midrule
\multirow{2}{*}{3$\times$BV20}
 & \qsm   & \textbf{168} & 3 \\
 & QuComm & 623 & 6 \\
\midrule
\multirow{2}{*}{QFT, QAOA, RCA}
 & \qsm   & \textbf{892} & 22.1 \\
 & QuComm & 5675 & 57 \\
\bottomrule
\end{tabular}
\end{table}

Under the trapped-ion setting \qsm finishes a round of the three BV programs $3.7\times$ faster than QuComm while consuming half as many EPR pairs.
It finishes a round of the three different programs in 0.89\,s, $6.4\times$ faster than QuComm at 5.7\,s, with 22 EPR pairs against 57.
\qsm's gains on single programs carry over to workloads that share one fabric.

\paragraph{Placement at run time.}
With first touch \qsm places every shot on the data qubits that are free when the shot starts.
Two of the three programs then fit on one QPU each.
Only the first shots of the third program are split across the QPUs.
Its later shots land on data qubits that the other programs have released, and they need no remote communication.
Table~\ref{tab:placement} in \S\ref{sec:case} compares the three placements under the trapped-ion setting over ten seeds.

First touch runs the three BV programs $8.6\times$ faster than the fixed split, as the packed placement does, and the three different programs $12.6\times$ faster than the fixed split and $1.3\times$ faster than the packed placement.
A round then consumes less than one EPR pair on average.

\section{Ablation of Runtime Mechanisms}
\label{app:ablation}

We disable \qsm's runtime mechanisms on the six workloads of Table~\ref{tab:single-performance} under the trapped-ion setting, using the same fabric.
\paragraph{Reading the table.}
Each configuration is a separate set of runs, and the full configuration is the baseline of this set.
Its times differ from Table~\ref{tab:single-performance} by a few percent because classical control time is wall-clock time and shifts when entanglement attempts start, and differences of a few percent between rows are within the spread across seeds.
QFT, QAOA, and BV occupy all data qubits on both QPUs, leaving no free destination for teledata.
Disabling teledata leaves their EPR-pair counts unchanged.
Table~\ref{tab:ablation} reports the results.
\begin{itemize}
  \item \textbf{No EPR pre-generation.} Each EPR pair is requested only when the operation that consumes it is ready.
  \item \textbf{No lookahead.} Each phase is planned at its own barrier, so the controller has no plans of upcoming phases when deciding teledata, pre-generation, and auxiliary reuse.
  \item \textbf{No cross-barrier auxiliaries.} Auxiliaries are retired at every barrier.
  \item \textbf{Retire after completion.} Each auxiliary is retired when its operation or batch completes.
  \item \textbf{No teledata.} Objects never move.
  \item \textbf{Telegate only.} Telegate is the only protocol, and pre-generation, lookahead, and cross-barrier auxiliaries are off.
  Auxiliary reuse within a phase and shared-target batches stay on.
\end{itemize}

\begin{table}[H]
\centering
\caption{Ablation under the trapped-ion setting.
Each cell shows completion time (ms) and EPR consumption per shot, averaged over ten seeds.}
\label{tab:ablation}
\small
\setlength{\tabcolsep}{3pt}
\begin{tabular}{@{}l r@{\ /\ }l r@{\ /\ }l r@{\ /\ }l r@{\ /\ }l r@{\ /\ }l r@{\ /\ }l@{}}
\toprule
Configuration & \multicolumn{2}{c}{QFT} & \multicolumn{2}{c}{QAOA} & \multicolumn{2}{c}{BV} & \multicolumn{2}{c}{RCA} & \multicolumn{2}{c}{Shor} & \multicolumn{2}{c}{MCTR} \\
\midrule
Full \qsm                  & 390 & 6 & 651 & 10 & 169 & 1 & 244 & 2 & 347 & 4 & 421 & 5 \\
No EPR pre-generation      & 516 & 6 & 682 & 10 & 169 & 1 & 245 & 2 & 419 & 4 & 470 & 5 \\
No lookahead               & 385 & 6 & 739 & 12 & 169 & 1 & 244 & 2 & 419 & 4 & 731 & 8 \\
No cross-barrier auxiliaries & 383 & 6 & 676 & 12 & 169 & 1 & 244 & 2 & 300 & 4 & 603 & 8 \\
Retire after completion    & 2247 & 36 & 2811 & 52 & 565 & 6 & 244 & 2 & 1245 & 19 & 840 & 16 \\
No teledata                & 383 & 6 & 639 & 10 & 169 & 1 & 298 & 4 & 347 & 4 & 421 & 5 \\
Telegate only              & 516 & 6 & 796 & 12 & 169 & 1 & 467 & 5 & 419 & 4 & 734 & 8 \\
\bottomrule
\end{tabular}
\end{table}

Auxiliary reuse lets later reads of a control share one auxiliary at the same QPU.
It matters most for QFT and QAOA, which read their controls many times.
Without it, these workloads need 36 and 52 EPR pairs, compared with 6 and 10 for full \qsm, and full \qsm finishes them $5.76\times$ and $4.32\times$ faster.
Teledata moves a qubit when its later accesses all happen at the other QPU.
For RCA, moving the carry qubit once cuts its EPR pairs from 4 to 2, and full \qsm finishes $1.22\times$ faster.
Cross-barrier auxiliaries keep an auxiliary when the next phase reads the same control.
They save 3 EPR pairs on MCTR and 2 on QAOA.
Lookahead gives the controller the plans of the next phases, which these decisions rely on, and it hides planning time behind execution.
Lookahead makes MCTR $1.74\times$ and Shor $1.21\times$ faster.
EPR pre-generation starts entanglement before an operation is ready, and it lowers the mean completion time of QFT by 24.4\% and Shor by 17.1\%.

We also disable the mechanisms on the three different programs of Table~\ref{tab:different-programs} under the trapped-ion setting with the fixed split and simultaneous arrivals.
Table~\ref{tab:multi-ablation} reports the time and the EPR pairs of one round.
Each program runs one shot in this set, compared with three in Table~\ref{tab:multi-performance}.
All ablation ratios use the full configuration from this set.
Retiring each auxiliary after completion raises EPR use by $4.1\times$ and slows the workload by $3.8\times$.
On a shared fabric auxiliary retention is the mechanism that matters, and the other mechanisms of Table~\ref{tab:multi-ablation} change the round time by less than 4\%.

\begin{table}[H]
\centering
\caption{Ablation on the three different programs under the trapped-ion setting with the fixed split.
Each cell shows the time per round (ms) and the EPR pairs per round, averaged over ten seeds.}
\label{tab:multi-ablation}
\small
\begin{tabular}{@{}lrr@{}}
\toprule
Configuration & Time & EPR \\
\midrule
Full \qsm                    & 994  & 23.6 \\
No EPR pre-generation        & 1012 & 21.6 \\
No lookahead                 & 1016 & 23.4 \\
No cross-barrier auxiliaries & 1006 & 23.9 \\
Retire after completion      & 3786 & 97.8 \\
Telegate only                & 1012 & 25.9 \\
\bottomrule
\end{tabular}
\end{table}

\section{IRIS and the Stack of Andreesen et al. under the Trapped-Ion Setting}
\label{app:iris}

We run IRIS~\cite{Yun2026IRIS} and the DQC stack of Andreesen et al.~\cite{Andreesen2026DQC} on the six benchmarks of Table~\ref{tab:single-performance} under the trapped-ion setting on the same two-QPU fabric.
Each system places a program with the mapper it ships with and plans it with its own compiler, and its plan runs on the executor of \S\ref{sec:impl}.
Table~\ref{tab:iris} reports their completion time per shot with the mapping and compilation time left out, next to \qsm's per-shot numbers from Table~\ref{tab:single-performance}.
These runs charge the measured per-QPU control time and no controller time to either system.

\begin{table}[H]
\centering
\caption{\qsm, IRIS, and the stack of Andreesen et al. under the trapped-ion setting.
Each cell shows completion time per shot (ms) and EPR pairs, averaged over ten seeds.
\qsm places programs by first touch, and the other two systems use the mappers they ship with.
Their mapping and compilation time is left out, and the averages in the text use unrounded times.}
\label{tab:iris}
\small
\begin{tabular}{@{}l r@{\ /\ }l r@{\ /\ }l r@{\ /\ }l@{}}
\toprule
Benchmark & \multicolumn{2}{c}{\qsm} & \multicolumn{2}{c}{IRIS} & \multicolumn{2}{c}{Andreesen et al.} \\
\midrule
QFT  & \textbf{383} & 6  & 1313 & 13 & 1351 & 16 \\
QAOA & \textbf{677} & 10 & 4400 & 44 & 3578 & 37 \\
BV   & \textbf{169} & 1  & 325  & 3  & 241  & 2  \\
RCA  & 244 & 2  & 244  & 2  & 632  & 7  \\
Shor & \textbf{347} & 4  & 1325 & 15 & 1980 & 20 \\
MCTR & \textbf{421} & 5  & 1025 & 11 & 1553 & 16 \\
\bottomrule
\end{tabular}
\end{table}

Both systems reuse entanglement within the communication blocks their schedulers form, and each block pays for its own pairs.
The access modes let one auxiliary serve every compatible read-like access of an object until a write-like access retires it, so QFT takes 6 pairs with \qsm against 13 and 16, and QAOA 10 against 44 and 37.
Each pair costs about 103\,ms under this setting, so completion time follows the pair count.
\qsm reduces completion time by 56.1\% on average compared with IRIS and by 66.6\% compared with the stack of Andreesen et al.